\documentclass[11pt]{amsart}
\usepackage[T1]{fontenc}
\usepackage[utf8]{inputenc}

\usepackage{amstext}
\usepackage{amsmath, amssymb, amsthm}
\numberwithin{equation}{section}
\usepackage{amssymb}
\usepackage[a4paper, total={6in, 9in}, centering]{geometry}
\usepackage{enumerate}
\usepackage[dvipsnames]{xcolor}
\usepackage{comment}
\usepackage{hyperref}
\usepackage{graphicx}
\usepackage{comment}
\usepackage{xfrac}

\newtheorem{theorem}{Theorem}[section]
\newtheorem{lemma}[theorem]{Lemma}
\newtheorem{proposition}[theorem]{Proposition}
\newtheorem{corollary}[theorem]{Corollary}
\newtheorem{remark}[theorem]{Remark}

\newtheorem{definition}[theorem]{Definition}

\newtheorem{alphthm}{Theorem}

\DeclareMathOperator{\trace}{tr}

\DeclareMathOperator{\Hess}{Hess}
\DeclareMathOperator{\Div}{div}

\DeclareMathOperator{\R}{\mathbb{R}}
\DeclareMathOperator{\Sph}{\mathbb{S}^{2}}
\DeclareMathOperator{\Long}{\pounds_{g,\mathrm{conf}}}
\DeclareMathOperator{\deltaVecLap}{\Delta_{\delta,\mathrm{conf}}}
\DeclareMathOperator{\gVecLap}{\Delta_{g,\mathrm{conf}}}
\DeclareMathOperator{\ScVecLap}{\Delta_{g_{Sc},\mathrm{conf}}}
\newcommand{\gE}{g_{\mathbb{E}^{3}}}

\title{On the extrinsic geometry of isolated systems at space-like infinity}
\author{R. Avalos, D. Maxwell, S. Senthil Velu, O. Vičánek Martínez}

\date{May 2026}

\begin{document}

\maketitle
\begin{abstract}
In this paper we analyse the extent to which the asymptotics of isolated gravitational systems can be controlled by curvature and matter decay conditions. We are motivated by asymptotic parity conditions satisfied by model explicit solutions, and which are commonly assumed in order to grant that the ADM center of mass and angular momentum are well-defined. We analyse whether the strong geometric controls present in these model solutions are enough to provide precise asymptotics in more general settings. Our main theorem shows that, in general, this cannot be done and that there exist (infinitely many) smooth asymptotically Schwarzschildian maximal initial data sets, with well-defined angular momentum, but where the extrinsic curvature has no asymptotic parity properties in any admissible asymptotic coordinate system. As a bypass, we provide delicate estimates for the components of the extrinsic curvature which are indeed controlled by curvature and matter. 
\end{abstract}


\section{Introduction}

In this paper we are interested in the understanding of the asymptotic structure of asymptotically Euclidean (AE) solutions to the Einstein constraint equations (ECE). These are considered to be appropriate models for isolated gravitational systems in the context of general relativity (GR). Through the celebrated work of Y. Choquet-Bruhat, it is today well-known that the Einstein equations admit a well-posed initial value problem for initial data $\mathcal{I}=(M^3,g,K,\mu,j,\Lambda)$ obeying the ECE \cite{CB-WellPosedness2,CB-WellPosedness1}:\footnote{See \cite{choquet2009general,RingstromBook} for updated references on this topic.}
\begin{align}\label{eq: ECEIntro}
\begin{split}
R_g - |K|_g^2 + (\mathrm{tr}_gK)^2 -2\Lambda&=2\mu,\\
\mathrm{div}_gK-d\mathrm{tr}_gK&=j,
\end{split}
\end{align}
where above $K\in \Gamma(T_2M)$ is a symmetric tensor which stands for the extrinsic curvature of the initial data set as an embedded hypersurface in the evolving space-time, while $\mu$ and $j$ denote, respectively, the energy and momentum densities associated with a specific matter model. Moving forward we adopt the notation $\tau := \mathrm{tr}_gK$, which stands for the mean curvature of the initial data set $\mathcal{I}$.

Isolated gravitational systems are modelled by initial data asymptotic to the canonical data of Minkowski space-time, given by $\mathcal{I}_{\mathbb{M}^4} = (\R^{3}, g_{\mathbb{E}^{3}}, K =0, \mu = 0, j=0, \Lambda =0)$. Thus, outside a compact set, $M^3$ is identified with $\mathbb{R}^3\backslash\overline{B}$ and the corresponding coordinates $\{x^i\}_{i=1}^3$ satisfy

\begin{align}\label{AEconditionsIntro}
g_{ij}(x)=\delta_{ij}+O_k(|x|^{-\sigma}),\:\: K_{ij}(x)=O_{k-1}(|x|^{-\sigma-1}),\:\: \mu,j_i=O(|x|^{-\rho}) \text{ as } |x|\to\infty,
\end{align}
for some appropriate $\sigma,\rho>0$ and $k\geq 2$.\footnote{For more precise definition, see Section \ref{SectionPreliminaries}.}

Our interest is the extent to which \eqref{eq: ECEIntro} determine the asymptotics of $(g,K)$ when $(\mu,j)$ decay rapidly. This question is closely tied to the conserved quantities of an isolated system. In particular, the ADM energy, linear momentum, angular momentum and center of mass $(E,P,J,C)$ are defined in terms of asymptotic formulas, highly sensitive to the asymptotics of $(g,K)$. In this paper we are in particular interested in $(P,J)$ which are impacted by the asymptotics of $K$, as can be noted by the definitions below
\begin{align}\label{ADMIntro}
\begin{split}
P_i(g,K) &:= \frac{1}{8\pi}\lim_{r \rightarrow \infty} \int_{\mathbb{S}^2_r} (K - \tau g)(\nu,\partial_{x^i}) \; d\mu_{\mathbb{S}^2_r},\\
J_i(g,K)&:= \frac{1}{8\pi}\lim_{r \rightarrow \infty}\int_{\mathbb{S}^2_r} (K - \tau g)(\nu,Y^{(i)}) \; d\mu_{\mathbb{S}^2_r},\\
\end{split}
\end{align}  
where above $\mathbb{S}_r\hookrightarrow \mathbb{R}^3$ denotes a topological sphere contained in the end of $M^3$; $\nu=\frac{x}{r}$ stands for its Euclidean outward pointing unit normal; $d\mu_{\Sph_r}$ for the volume element induced on $\mathbb{S}^2_r$ by the Euclidean metric; and $Y^{(i)}$, $i=1,2,3$, stand for the basic rotation Killing fields of $\mathbb{E}^3$.

It is evident from \eqref{ADMIntro} that both $(P,J)$ are highly sensitive to the asymptotic behaviour of $(g,K)$ and, at first sight at least, to the choice of asymptotic coordinates. A central problem is therefore to identify conditions under which they are finite and geometrically meaningful. For the energy and linear momentum, the situation is well understood: the decay threshold $\sigma>1/2$, together with appropriate integrability of the matter fields, gives geometrically well-defined quantities \cite{BartnikMass,Bartnik1}. In contrast, for $(C,J)$ the situation is more delicate and there is currently no exact parallel to the sharp criteria of \cite{BartnikMass,Bartnik1} in order to understand the convergence and invariance properties of these finer quantities. Thus, when studying the ADM center of mass and angular momenta, it has been typical to assume that $(g,K)$ obey special asymptotics, commonly referred to as the Regge-Teitelboim (RT) parity conditions. These conditions amount to the existence of asymptotic coordinates $\{x^i\}_{i=1}^3$ for $M^3$ with respect to which the functions $g(\partial_{x^i},\partial_{x^j})$ and $K(\partial_{x^i},\partial_{x^j})$, $i,j=1,2,3$, obey special parity properties. Explicitly, the odd-part of $g(\partial_{x^i},\partial_{x^j})$ and the even-part $K(\partial_{x^i},\partial_{x^j})$ are assumed to decay faster as $|x|\to\infty$, where the exact rates may vary from problem to problem. 


The appeal to RT-type conditions as \emph{a priori} hypotheses can be motivated by model explicit solutions for isolated systems (such as the exterior Kerr family), which do indeed obey strong versions of these RT conditions. Also, in the case of AE Riemannian manifolds $(M^3,g)$ \emph{Schwarzschildian} asymptotic expansions for $g$ appear to be natural hypotheses in several Riemannian problems (such as \cite{EichmairWillmore,EichmaierMetzger,HY}). In such cases, $(M^3,g)$ is assumed to have an asymptotic expansion of the form:
\begin{align}\label{SchwarzExpansionIntro}
g_{ij}=\Big(1 + \frac{A}{|x|}\Big)\delta_{ij} + O_2(|x|^{-2}), \text{ as } |x|\to\infty,
\end{align}
where $A$ is a constant related to $E(g)$. Moreover, the asymptotic Newtonian limit expected for isolated systems further suggests the existence of asymptotic space-time observers and coordinates of $M^3$ where (\ref{SchwarzExpansionIntro}) should hold. All this motivates understanding geometric conditions guaranteeing the existence of asymptotic coordinates where an initial data set $\mathcal{I}$ has RT-type asymptotic expansions. Such a program should aim at understanding the geometric and physical nature of the associated \emph{privileged} structure of infinity.

In the purely Riemannian setting, there are well-known geometric conditions yielding coordinates $\{x^i\}_{i=1}^3$ in which an AE manifold $(M^3,g)$ admits an expansion as in (\ref{SchwarzExpansionIntro}). One may assume that $g$ is conformally flat outside a compact set and that $R_g=O_{{k+2}}(|x|^{-3-\epsilon})$ for some $k\in \mathbb{N}_0$ and $\epsilon>0$, as in \cite{CorvinoCOM}; or that $(M^3,g)$ arises as a \emph{stereographic projection} of a Yamabe positive closed manifold $(\hat{M}^3,\hat{g})$, as in \cite[Section 6]{LeeParker}.  More recently, the first named author has produced a characterisation that extends both of these ideas \cite{AvalosCompactification}. There, an AE manifold $(M^3,g)$ obeying the \emph{mass-decay condition} $\sigma\in (\frac{1}{2},1)$ and satisfying:
\begin{align}\label{CottonConditions}
\begin{split}
C_g&\in L^{q}_{\gamma}(M,d\mu_g),  \text{ where } -6<\gamma<-4, \: q:= \frac{3}{6+\gamma} \text{ and } \\
R_g&\in L^p_{-3-\epsilon}(M,d\mu_g), \text{ where } \: p>3, \: \epsilon>0,
\end{split}
\end{align}
is granted to admit first-order Schwarzschildian coordinates $\{z^i\}_{i=1}^3$, these being constructed as the Kelvin transform of a normal coordinate system of an optimal regularity element $\bar{g}\in [\hat{g}]$, where $(\hat{M}^3,\hat{g})$ stands for the (a priori) $C^{0,\alpha}(\hat{M})$ 1-point conformal compactification of $(M^3,g)$. Above, $C_g$ stands for the conformally invariant Cotton tensor of $g$ and the spaces $L^p_{\delta}(M,dV_g)$ denote weighted $L^p$-spaces following the same conventions as in \cite{BartnikMass}. Moreover, if in addition to (\ref{CottonConditions}) one assumes that
\begin{align}\label{CottonConditions.2}
R_g&\in L^p_{-4-\epsilon}(M,dV_g), \text{ where } \: p>3, \: \epsilon>0,
\end{align}
then the ADM center of mass of converges in the $\{z^i\}_{i=1}^3$-coordinates \cite[Theorem C]{AvalosCompactification}. 

We intend to build on top of the results of \cite{AvalosCompactification}, focusing now on the extrinsic geometry of the initial data set. This leads us to the question motivating the present work, which can presented as follows: Can geometric decay assumptions on $g$ together with decay of $(\tau,\mu,j)$ force $K$ to satisfy RT-type parity properties with respect to the Schwazschildian coordinates for $g$? This would be compatible with the model Kerr data, for which the metric is asymptotically Schwarzschildian (AS), the canonical slices are maximal, and $K=O(|x|^{-3})$. The question is therefore whether some remnant of this behaviour follows from geometric assumptions and the constraint equations, rather than being imposed as an asymptotic coordinate condition. Our first main result shows that, in general, the answer is negative.

When analysing the asymptotic behaviour of $K\in \mathcal{I}$, we can only hope that there is something about the ECE (\ref{eq: ECEIntro}) that imposes asymptotic controls of full $K$ in terms of $\mu,j,\tau$ and curvature properties of $g$. Thus, let us start splitting $K$ into different geometric components and analyse how much control (\ref{eq: ECEIntro}) provindes on them. Letting $(M^3,g)$ be a smooth AE manifold, any symmetric $(0,2)$-tensor field $K\in W^{1,2}_{-1-\sigma}(M)$, with $\sigma\in (0,1)$, can be uniquely decomposed as (see \cite[Theorem 4.6]{MaxwellRoughAE}):
\begin{align}\label{YorkDecompIntro}
K=\pounds_{g,\mathrm{conf}}X + U + \frac{\mathrm{tr}_gK}{3} g,
\end{align}
where above $U$ is a $g$-TT tensor (\emph{i.e} $\mathrm{tr}_gK,\mathrm{div}_gU=0$), $X\in W^{2,2}_{-\sigma}(M;TM)$ and the \emph{longitudinal part}
\begin{equation}\label{ConfLie}
\begin{split}
\pounds_{g,\mathrm{conf}}X:= \pounds_Xg - \frac{2}{3}\mathrm{div}_gX g
\end{split}
\end{equation}
is the conformal Lie derivative of $X,$ whose kernel consists of conformal Killing vector fields of $g$ and, given $X$, assigns a symmetric traceless $(0,2)$-tensor to it.

In (\ref{YorkDecompIntro}), $\tau=\mathrm{tr}_gK$ will be taken as a controlled parameter, and thus the hope is to get controls on $(X,U)$ in terms of $\mu,j,\tau$ and curvature properties of $g$. Controls on $X$ can be gained by plugging (\ref{YorkDecompIntro}) into the momentum equation of (\ref{eq: ECEIntro}), which leads to an elliptic PDE on $X$ of the form:
\begin{align}\label{eq: X-MomentumEq}
\Delta_{g,\mathrm{conf}}X=\frac{2}{3}d\tau +j,
\end{align} 
where $\Delta_{g,\mathrm{conf}}$ is the elliptic operator defined by $\Delta_{g,\mathrm{conf}}X:= \mathrm{div}_g(\pounds_{g,\mathrm{conf}}X)$. The study of the asymptotic behaviour of $X$ in terms of the right-hand side of (\ref{eq: X-MomentumEq}) via elliptic theory on the weighted Sobolev spaces $W^{k,p}_{-\sigma}(M)$ has a long history, going back to \cite{BartnikMass,CB-C,Lockhart,MaxwellRoughAE,McOwen,NirenbergWalker}, and the associated Fredholm theory has been recently substantially extended in \cite{bieri2025asymptotically}, providing a parallel theory for $\Delta_{g,\mathrm{conf}}$ to that developed by R. Bartnik for $\Delta_g$ in \cite{BartnikMass}.\footnote{See also \cite[Appendix A]{AvalosCompactification} for a correction concerning \cite[Proposition 1.6]{BartnikMass}.} The moral of this being that one can indeed transfer decay properties of $\tau,j$ and $g$ to $X$ via (\ref{eq: X-MomentumEq}). Thus, gaining full asymptotic control of $K$ depends on whether we can also control the TT part $U$ of $K$. 

Understanding the set of TT tensors of a Riemannian manifold $(M^3,g)$ is a question of interest on its own right, for instance in the context of the conformal method associated with the ECE \cite{IsenbergCMC,MaxwellRoughClosed,MaxwellRoughAE}. In our setting, we aim to at least understand such TT tensors asymptotically in the context of AE manifolds, and the main question is whether the decay rate of these tensors is indeed dictated by the asymptotic behaviour of $g$ (parallel to the case for asymptotically harmonic functions). 

We show that the space of such TT tensors is rich and its elements have very flexible asymptotics. Indeed, we can construct TT-tensors on $\mathbb{E}^3$ with rather arbitrary decay. This leads to solutions of the ECE with no parity behaviour. More precisely:
\begin{alphthm}\label{ThmA}
Let $M^3$ be a 3-manifold which supports a Yamabe-positive AE metric. Let $\alpha>\frac{3}{2}$ be such that $\alpha \not\in \big\lbrace \sqrt{\frac{k(k+1)}{2}} + 3 \: :\: k\in \mathbb{N} \big\rbrace,$ and let $U_0$ be a smooth symmetric $(0,2)$-tensor on the asymptotic end which is TT with respect to the Euclidean metric such that 
\begin{align}\label{ThmA-TTAnzats}
U_0 = O_{\infty}(|x|^{-\alpha}) \text{ as } |x|\to \infty.
\end{align} 
Then, there exists a maximal vacuum initial data set $(M,\tilde g,\tilde K)$ such that $\tilde g$ is AS and
\begin{enumerate}
\item If $\alpha\in (\frac{3}{2},2)$, then $\tilde K - U_0 = o_{\infty}(|x|^{-\alpha})$ as $|x|\to \infty$;
\item If $\alpha\geq 2$, then $\tilde K - U_0 = O_{\infty}(|x|^{-2})$ as $|x|\to \infty$.
\end{enumerate}
In particular, for $\alpha=2$ there exist such $U_0$ so that $\tilde{K}=O_{\infty}(|x|^{-2})$ (and no better) and has no particular asymptotic parity behaviour either with respect to the structure of infinity by $\Phi_x$ defined by the coordinates $x^i,$ or any admissible structure of infinity compatible with it. Moreover, the angular momentum of $(M,\tilde g,\tilde K)$ is well defined with respect to $\Phi_x$.
\end{alphthm}

Concerning the above theorem, let us highlight that in the course of its proof it is shown that Euclidean TT tensors satisfying \eqref{ThmA-TTAnzats} can always be constructed for any such $\alpha$. Thus, the above theorem gives a negative answer to the geometric RT problem: Even if the intrinsic geometry selects a Schwarzschildian structure of infinity, no corresponding parity of the extrinsic curvature can be proven in general. In the setting of Theorem \ref{ThmA} there exist infinitely many such counterexamples, where the obstruction is carried precisely by the TT component of $K$. The last part of the theorem moreover shows that this is not a coordinate issue, since the same behaviour persists under any asymptotic rigid motion.\footnote{See Definition \ref{DefAsymptoticChanges} for a precise statement of the meaning of admissible structures of infinity.} This is consistent with the existence of AE initial data failing RT-type conditions found in \cite{cederbaum2023coordinates,cederbaum2026geometrically}.

Our second main result concerns the longitudinal part of the extrinsic curvature. In view of Theorem \ref{ThmA}, the failure of parity for the full $K$ makes it important to identify exactly what is controlled by the ECE. Moreover, the proof of Theorem \ref{ThmA}, in particular concerning the behaviour of the angular momentum, relies on the understanding of each individual component of $K$ to relatively high-order, and thus makes use of the following theorem:
\begin{alphthm}\label{ThmB}
Let $\mathcal{I} = (M^3,g,K,j,\mu)$ be an initial data set, where $(M^3,g)$ is $AS_k(m,\epsilon,\Phi_x)$, $k\geq 2$ and $\epsilon>0$, with $\mathrm{tr}_gK = W^{k-1,2}_{-3-\varepsilon}(M)$ and $j=W^{k-1,2}_{-4-\varepsilon}(M)$ for some $\varepsilon \in (0,1)$. Let $X\in \Gamma(TM)$ stand for the vector field appearing in the York-decomposition (\ref{YorkDecompIntro}) for $K$. Then: 
\begin{align}\label{X-BootstrapIntro}
\text{If } X = o(1) \text{ as } |x|\to\infty \Longrightarrow X\in W^{k,2}_{-\eta}, \text{ for all } \eta<1
\end{align}
and we have the following asymptotic expansion for $X$ with respect to $\Phi_x$:
    \begin{equation}\label{X-ExpansionIntro}
\begin{split}
    X_{j}(x) =-\frac{1}{32\pi}\bigg(&\frac{7c_{j}}{|x|} + \frac{(c \cdot x)x_{j}}{|x|^3}
    -\frac{81mc_j}{8|x|^{2}} -\frac{9m(c\cdot x)x_j}{4|x|^{4}} -7\frac{d^{k}_{j}x_k}{|x|^3}  + \frac{d_{j}^{k}x_k}{|x|^3} + \frac{(\trace d)x_j}{|x|^3}
    \\ &  - 3\frac{d_{kl}x^kx^lx_j}{|x|^5}\bigg) + W^{k,2}_{-2-\varepsilon}.
\end{split}
\end{equation}
Moreover, if $k\geq 3$, then the constants $c_j,d_{ij}$ appearing in the above expansion are, respectively, carriers of linear and angular momentum and can be estimated in terms of the data $(j,\tau)$:
\begin{equation}\label{Monta-Estimates}
|c^i|+|\varepsilon_{ijk}d^{[jk]}| \leq C\| j + d\tau\|_{L^{2}_{-\rho-4}(M)}, \quad i \in \{1,2,3\}
\end{equation}
for some $\rho\in (0,1),$ and a fixed constant $C=C(g,\rho)>0$.\footnote{This is granted by Propositions 3.11 and 3.15.}

\end{alphthm}

\begin{remark}
We highlight that in (\ref{X-BootstrapIntro}), in the condition $X=o(1)$ no asymptotic behaviour for any derivatives of $X$ is assumed. Under stronger conditions assuming decay for derivatives of $X$ and $j$, more elementary proofs of this implication can be written.
\end{remark}

\begin{remark}
We highlight that under further controls on $R_g$ and $\mu$ the above theorem can be used to grant convergence of the full angular momentum with respect $\Phi_x$, as shown in Corollary \ref{cor: convergence ADM-AM full K}.
\end{remark}

Theorem \ref{ThmB} improves the existing asymptotic theory for the momentum constraint. Various forms of asymptotic expansions for solutions of the vector constraint have appeared in the literature; our approach follows the framework recently developed in \cite{bieri2025asymptotically}. This allows us, first, to prove a bootstrap result which is of independent interest: starting only from the point wise condition $X=o(1)$, with no a priori decay assumptions on derivatives of $X$, we recover the full decay $X=O(|x|^{-1})$ together with its derivatives. The hypotheses are substantially weaker than those usually imposed in earlier asymptotic analyses. We then combine the refined Sobolev asymptotics with the Schwarzschildian structure of the metric to carry the expansion one order further than in \cite{bieri2025asymptotically}, thereby identifying the next-order coefficients relevant to angular momentum. At the same time, this argument closes a gap in the classical analyses of Beig \cite{beig1998generalized,beig1996momentum}: the passage from the mere condition $X=o(1)$ to $W^{2,p}_{\delta}$ for $\delta<0$ cannot be taken for granted, and is precisely supplied here by the recently developed Fredholm theory of \cite{bieri2025asymptotically}. Moreover, we have dropped full conformal flatness, vacuum and maximality assumptions as seen in \cite{bowen-york1980}. 

Putting together Theorems A and B, we obtain a  rich class of asymptotically Schwarzschildean initial data sets which are asymptotically maximal and with fast decaying matter.

With all the above in mind, this paper is organised as follows. In Section \ref{SectionPreliminaries} we introduce definitions and results that will be used along the paper, in particular establishing our conventions. In Section \ref{Section-XExpansion} we prove Theorem \ref{ThmB} while in Section \ref{TT-Section} we establish Theorem \ref{ThmA}.

\section{Preliminaries}\label{SectionPreliminaries}

\subsection{Weighted function spaces}

In this section we introduce our conventions for weighted Sobolev spaces, tailored to our asymptotic structure. These will play an important role in the main sections as suitable domains for the partial differential operators on AE manifolds. In what follows, we will adopt the conventions given in \cite{BartnikMass} for the weight parameter, which has become the most common one in current literature. 

\begin{definition}\label{WeightedSobolevNormsDefs}
Let $E\rightarrow \mathbb{R}^n$ be tensor bundle over $\mathbb{R}^n$. The weighted Sobolev space $W^{k,p}_{\delta}$, with $k$ a non-negative integer, $1<p<\infty$ and $\delta\in\mathbb{R}$, of sections $u$ of $E$, is defined as the subset of $W^{k,p}_{loc}$ for which the norm 
\begin{align}\label{WeightedSobolevNorm}
\Vert u\Vert_{W^{k,p}_{\delta}(\mathbb{R}^n)}:= \sum_{|\alpha|\leq k}\Vert \sigma^{-\delta-\frac{n}{p}+|\alpha|}\partial^{\alpha}u \Vert_{L^p(\mathbb{R}^n)}
\end{align}
is finite, where $\sigma(x):= (1+|x|^2)^{\frac{1}{2}}$ and $\alpha$ denotes an arbitrary multi-index.

Similarly, the weighted $C^{k}_{\delta}$-spaces are given by sections $u\in \Gamma(E)$, whose components are $k$-times continuously differentiable and which satisfy
\begin{align}\label{WeightedC^k-Norm}
\Vert u\Vert_{C^{k}_{\delta}(\mathbb{R}^n)}:= \sum_{|\alpha|\leq k}\sup_{x\in\mathbb{R}^n}\sigma^{-\delta+|\alpha|}|\partial^{\alpha}u(x)|<\infty.
\end{align}
\end{definition}

The above weighted Sobolev spaces inherit similar density, embedding and multiplication properties to those known for standard Sobolev spaces, and these properties can be reviewed, for instance, in \cite{BartnikMass,CB-C}.

Let us now consider a manifold $M^n$ admitting a compact subset $\mathcal{K}\subset M^n$ and a smooth diffeomorphism $\Phi^x_0:U_0:= M^n\backslash\mathcal{K}\to \mathbb{R}^n\backslash \overline{B_R(0)}$, which we use to induce asymptotic Cartesian coordinates $\{x^i\}_{i=1}^n$ on $U_0$. We then say that $M^n$ is Euclidean at infinity. Using a finite number of coordinate charts covering the compact region $\mathcal{K}$, say $\{U_i,\Phi_i\}_{i=1}^N$ and considering a partition of unity $\{\eta_i\}_{i=0}^{N}$ subordinate to the coordinate  cover $\{U_i,\Phi_i\}_{i=0}^{N}$ of $M^n$ we may introduce the spaces $W^{k,p}_{\delta}(M)$ as follows. Given a tensor bundle $E\xrightarrow{\pi} M$, consider the tuple $\{U_i,\Phi_i,\eta_i,\rho_i\}_{i=0}^{N}$, where $\rho_i:\pi^{-1}(U_i)\to U_i\times \mathbb{R}^r$, $r=\mathrm{rank}(E)$, denote the trivialisations of the tensor bundle $E$ over $U_i$, and define $W^{k,p}_{\delta}(M;E)$ to be the subset of $W^{k,p}_{loc}(M;E)$ such that 
\begin{align}\label{GlobalWeightedAENorm}
\Vert u\Vert_{W^{k,p}_{\delta}(M;E)}&:= \sum_{i=1}^N\Vert{\Phi^{-1}_i}^{*}(\tilde{\rho}_i\circ\eta_i u)\Vert_{W^{k,p}(U_i)} + \Vert {\Phi^{-1}_0}^{*}(\tilde{\rho}_i\circ \eta_i u)\Vert_{W^{k,p}_{\delta}(\mathbb{R}^n)}<\infty,
\end{align}
where $\tilde{\rho}_i$ denotes the projection of $\rho_i$ onto its second factor.  Clearly, a similar construction can be used to extend the definition of $C^{k}_{\delta}$-spaces to $C^{k}_{\delta}(M^n;E)$. Then, embedding theorems for $W^{k,p}_{\delta}(M;E)$ can be deduced from those of $W^{k,p}(\Omega)$, $\Omega\subset\subset \mathbb{R}^n$, and $W^{k,p}_{\delta}(\mathbb{R}^n)$, and we refer the reader again to \cite{BartnikMass,CB-C} for further details.

Appealing to Sobolev spaces, let us introduce the key concept of AE manifolds.
\begin{definition}[AE manifolds]\label{AE-Manifolds}
We will say that a Riemannian manifold $(M^3,g)$ is $W^{k,p}_{-\sigma}$-AE (respectively $C^{k}_{-\sigma}$-AE) if:
\begin{enumerate}
\item $M^3$ is Euclidean at infinity with a structure of infinity given by $\{U,\Phi_x\}$ and providing asymptotic coordinates $\{x^i\}_{i=1}^3$;
\item $g\in W^{k,p}_{loc}$ for some $k>\frac{3}{p}$ (respectively $g\in C^{k}_{loc}$);
\item $g(\partial_{x^i},\partial_{x^j})-\delta_{ij}\in W^{k,p}_{-\sigma}(\mathbb{R}^3\backslash\overline{B_R(0)})$ for some $\sigma>0$ (respectively $g(\partial_{x^i},\partial_{x^j})-\delta_{ij}\in C^{k}_{-\sigma}(\mathbb{R}^3\backslash\overline{B_R(0)})$).
\end{enumerate}
\end{definition}

\subsection{AE initial data sets}

We can now introduce the definition of AE initial data sets as follows:
\begin{definition}\label{def: AE IDS}
We say that an initial data set $\mathcal{I}=(M^3,g,K,\mu,j)$ is $W^{k,p}_{-\sigma}$-AE (respectively $C^{k}_{-\sigma}$-AE), $\sigma>0$, $k\geq 2$ and $p>\frac{3}{2}$, if $(M^3,g)$ is  $W^{k,p}_{-\sigma}$-AE (respectively $C^{k}_{-\sigma}$) and $K \in W^{k-1,p}_{-\sigma-1}(M)$ (respectively $C^{k-1}_{-\sigma-1}$).

\end{definition}

As was highlighted during the introduction, AS initial data sets play a distinguished role during the core of this paper, and thus we introduce the following definition: 
\begin{definition}\label{def: AS IDS}
Given numbers  $m\in \mathbb{R}$, $k\in\mathbb{N}$ with $k\geq 2$, $\epsilon>0$, we say that an AE manifold $(M^3,g)$ is a AS of mass $m$ and of type $AS_{k}(m,\epsilon,\Phi_x)$ if there exists a structure of infinity $\Phi_x$ with coordinates $\{x^i\}_{i=1}^3$ such that: 
\begin{align}
g(\partial_{x^i},\partial_{x^j})=\left(1+\frac{2m}{|x|}\right)\delta_{ij}+O_{k}(|x|^{-1-\epsilon}) \text{ as } |x|\to\infty.
\end{align}
We then say that an initial data set $\mathcal{I}=(M^3,g,K,\mu,j)$ is AS of type $AS_{k}(m,\epsilon,\Phi_x)$ if $(M^3,g)\in AS_{k}(m,\epsilon,\Phi_x)$.
\end{definition}

Let us now distinguish the Kerr (exterior) space-time and its initial data. The relevance of this model solution is that it is expected to accurately represent the equilibrium configuration of realistic isolated systems. Mathematically, this is captured by its expected uniqueness and stability properties. In the context of our work, Kerr (canonical) initial data $(M,g_{kerr},K_{kerr},\mu=0,j=0)$, provides an example of a well-motivated AS initial data set with extremely well-controlled asymptotic geometry. Namely, in Cartesian coordinates $\{x^i\}_{i=1}^3$ associated to the Boyer-Lindquist spherical coordinates, one has
\begin{equation}\label{KerrID-Asympt}
\begin{split}
    (g_{kerr})_{ij} &= \left(1 + \frac{2m}{|x|}\right)\delta_{ij} + O_\infty(|x|^{-2}),
    \\ (K_{kerr})_{ij} &= \frac{3}{|x|^{3}}\Big(\eta_i\,\epsilon_{jkl}J^{k}\eta^{l}+\eta_j\,\epsilon_{ikl}J^{k}\eta^{l}\Big) + O_{\infty}(|x|^{-4}),
\end{split}
\end{equation}
where $J$ is the ADM angular momentum of the Kerr initial data set, and $\eta := \frac{x}{|x|}$. Moreover, the initial data set satisfies:
\begin{equation}
    R_{kerr} = O(|x|^{-6}), \:\: \tau_{kerr}\equiv 0.
\end{equation}
Also, due to the momentum constraint one sees that $K_{kerr}$ is fully TT. For further details and the construction of Kerrian initial data sets, we refer the reader to e.g. \cite{Dain2001TwoKerr,Dain2006Variational,Dain2008JDG}.

\subsection{Yamabe invariants}

In this section we recall some classical definitions concerning the Yamabe invariant, both for compact manifolds and AE manifolds. These appear within Theorem \ref{ThmA} and are also used in Section \ref{TT-Section}. In both settings, the Yamabe problem has been extensively studied and for details we refer the reader to classical references, such as \cite{LeeParker} in the case of compact manifolds and \cite{MaxwellDiltsYamabeAE,MaxwellRoughAE} for AE manifolds.

Let $(M^n,\gamma)$ be a smooth closed Riemannian manifold with $n\geq3$ and define
\begin{align*}
\begin{split}
\mathcal{A}:W^{1,2}(M)\times W^{1,2}(M)&\to \mathbb{R}\\
(\varphi_1,\varphi_2)&\mapsto \int_M\left(a_n\langle \nabla\varphi_1,\nabla\varphi_2\rangle_{\gamma} + R_{\gamma}\varphi_1\varphi_2\right)d\mu_{\gamma}
\end{split}
\end{align*}
where $a_n:= 4\frac{n-1}{n-2}$. Sobolev embeddings guarantee that the above is a well-defined bilinear functional on $W^{1,2}(M)$. Related to the associated quadratic form, for each $1\leq q\leq \frac{n}{n-2}$, we define:
\begin{align}\label{q-Yamabe.1}
J_{\gamma,q}(\varphi):= \frac{\mathcal{A}(\varphi,\varphi)}{\Vert\varphi\Vert^{2}_{L^{2q}(M,d\mu_{\gamma})}} =\frac{\int_M\left(a_n|\nabla\varphi|^2_{\gamma} + R_{\gamma}\varphi^2 \right)d\mu_{\gamma}}{\left(\int_M\varphi^{2q}d\mu_{\gamma} \right)^{\frac{1}{q}}}.
\end{align}
It is easy to verify that $J_{\gamma,q}$ are all bounded from below for any $1\leq q\leq \frac{n}{n-2}$, and we can therefore consider their infima. The case $q=\frac{n}{n-2}$ is of particular interest, since it gives rise to a conformal invariant known as the Yamabe invariant and is given by:
\begin{align}\label{YamabeCompact}
Y([g]):= \inf_{\underset{\varphi\not\equiv 0}{\varphi\in W^{1,2}}}\frac{\mathcal{A}(\varphi,\varphi)}{\Vert \varphi\Vert^2_{L^{2^{*}}(M,d\mu_{\gamma})}}, 
\end{align}
where $2^{*}=\frac{2n}{n-2}$ denotes the value for the critical Sobolev embedding $W^{1,2}(M)\hookrightarrow L^{2^{*}}(M)$.

When $(M^n,g)$ is an AE manifold, we may proceed along the same lines outlined above to find a parallel conformal invariant to \eqref{YamabeCompact}. Indeed, in this case we may consider the following definition, also giving rise to a well-defined conformal invariant:
\begin{align}\label{YamabeAE}
Y([g]):= \inf_{\underset{\varphi\not\equiv 0}{\varphi\in C^{\infty}_0(M)}}\frac{\int_M\left(a_n|\nabla\varphi|^2_{g} + R_{g}\varphi^2 \right)d\mu_{g}}{\Vert \varphi\Vert^2_{L^{2^{*}}(M,d\mu_{g})}}.
\end{align}
The Yamabe problem has also been substantially studied in the context of AE manifolds, and we refer the reader to \cite{MaxwellDiltsYamabeAE,MaxwellRoughAE} for further details. 

\subsection{The conformal method}
Finally, we briefly recall the conformal method associated with the ECE, which reformulates the Einstein constraint equations \eqref{eq: ECEIntro} as a coupled elliptic system.\footnote{For a detailed description, we refer the reader to \cite[Chapter VII]{choquet2009general}.} Since we will only appeal to this method in the context of vacuum initial data, we restrict the exposition to this case for simplicity. The objective is thus to construct initial data sets $(M^3,g,K)$ solving the vacuum constraint equations by transforming \eqref{eq: ECEIntro} into an elliptic PDE system. With this in mind, we prescribe the conformal class $[g]$ in terms of a fixed Riemannian metric $\gamma$ and consider the associated conformal factor as one of our unknowns, where we look for $(g,K)$ as:
$$
 g = \varphi^{4} \gamma, \qquad
 K = \varphi^{-2}\bigl(U+\pounds_{\gamma,\mathrm{conf}}X\bigr) +\frac{\tau}{3} g,
$$
where $\varphi>0$ is the corresponding conformal factor, $X\in \Gamma(TM)$, $U$ is a freely prescribed $\gamma$-TT tensor, and the mean curvature $\tau:= \mathrm{tr}_gK$ is also taken to be a prescribed datum. Substituting this ansatz into the vacuum ECE, one sees that the Hamiltonian constraint is transformed into a Lichnerowicz equation:
\begin{align}\label{eq: lichnerowicz}
-8\Delta_g\varphi + R_g\varphi = \bigl|U+\pounds_{\gamma,\mathrm{conf}}X\bigr|_{\gamma}^2\,\varphi^{-7} + \frac{2}{3}\tau^2\varphi^5
\end{align}
while the momentum constraint is transformed into a PDE for $X$:
$$
\Div_{\gamma}\bigl(\pounds_{\gamma,\mathrm{conf}}X\bigr) = \frac{2}{3}\varphi^6\nabla\tau.
$$
These form a coupled elliptic system for the unknowns $(\varphi,X)$. Once this system is solved, the resulting data $ \mathcal I=(M^3, g, K)$ defines a vacuum initial data set conformal to the prescribed background data and satisfying the ECE.

\section{Proof of Theorem \ref{ThmB}}\label{Section-XExpansion}

\subsection{A Multipole Expansion for $\Long X$}\label{subsection X}
Our goal in this section is to establish Theorem \ref{ThmB}. To this end, we first
need to derive an asymptotic expansion for the vector field
$X\in\Gamma(TM)$ associated with the decomposition \eqref{YorkDecompIntro}.
As previously discussed, a delicate point in
this analysis is to obtain a priori improved decay for $X$ and its derivatives
starting only from the condition $X = o(1)$ as $|x| \rightarrow \infty$. We therefore begin with the following result, which clarifies a gap in the
available literature by combining the weighted elliptic regularity theory of
\cite{CB-C} with recent results of
\cite{bieri2025asymptotically}.

\begin{proposition}\label{prop: first improvement}
    Let $(M^3,g)$ be a smooth $W^{k,2}_{-\sigma}-$AE manifold with respect to a structure of infinity $\Phi_x$ with coordinates $\{x^i\}_{i=1}^3$, with $\sigma\in (0,1)$ and $k\in \mathbb{N}$ such that $k\geq 2$. If $X = o(1)$ as $|x|\to\infty$ and $\gVecLap X\in W^{k-2,2}_{-2-\sigma}(M)$, then $X \in W^{k,2}_{-\sigma}(M).$ 
\end{proposition}

\begin{proof}
Consider $Y := \gVecLap X \in W^{k-2,2}_{-2-\sigma}(M).$ By \cite[Theorem 4.6]{MaxwellRoughAE} the operator 
$$\gVecLap: W^{k,2}_{-\sigma}(M)\to W^{k-2,2}_{-2-\sigma}(M)$$
is an isomorphism. Hence there is a unique vector field $Z\in W^{k,2}_{-\sigma}(M)$ with $\gVecLap Z=Y.$ Denoting $\bar{X}:=X-Z,$ this implies 
\begin{equation}
\begin{split}
    \gVecLap\bar{X}&=0,\label{eq: Delta-conf X-bar} \\
    \bar{X}&=o(1) \text{ as } |x|\to\infty.
    \end{split}
\end{equation}
Thus $\bar{X} \in L^{2}_{\rho}(M)$ for any $\rho \in (0,1),$ and $\gVecLap \bar{X} \in L_{\rho - 2}^2(M)$. By \cite[Theorem 4.2]{CB-C}, this implies that $\bar{X} \in W^{k,2}_{\rho}(M)$. Moreover, by \cite[Proposition 3.2]{bieri2025asymptotically}, $\dim\left(\ker\gVecLap \Big|_{W^{2,2}_{\rho}(M)}\right)=3$, and there exist constants $\{c^i\}_{i=1}^3$ such that
\begin{align*}
    \bar{X}-c^i\partial_{x_i}\in W^{k,2}_{-\sigma}(\mathbb{R}^3\backslash\overline{B_R(0)})\hookrightarrow C^{0}_{-\sigma}(\mathbb{R}^3\backslash\overline{B_R(0)}).
\end{align*}
But since $\bar{X}=o(1)$ as $|x|\to\infty$, then the constants $c^i$ must vanish and $\bar{X}\in W^{k,2}_{-\sigma}(M).$ By \eqref{eq: Delta-conf X-bar} together with \cite[Theorem 4.6]{MaxwellRoughAE}, this implies $X=Z\in W^{k,2}_{-\sigma}(M).$
\end{proof}

\begin{remark} The decay requirement stated in Proposition \ref{prop: first improvement} is sharp, as can be seen by considering vector fields like $X^i:=\frac{1}{\log |x|}=o(1),$ where second derivatives decay like $o(|x|^{-2}),$ but $X\not\in W^{2,p}_{-\alpha}$ for any $\alpha>0.$
\end{remark}

\begin{corollary}\label{thm: first bootstrap}
Let $\mathcal{I} = (M^3,g,K,j,\mu)$ be a smooth initial
data set, and $(M^3, g)$  $W^{k,2}_{-\sigma}-$AE 
with respect to a structure of infinity $\Phi_x$, with
$\sigma\in (0,1)$ and $k\in \mathbb{N}$ such that $k\geq 2$. Assume that the
vector field $X$ in the York decomposition of $K$ given by
\eqref{YorkDecompIntro} satisfies $X=o(1)$ as $|x|\to\infty$. Assume moreover that
$$
    j \in W^{k-2,2}_{-\rho}(M^3),
    \qquad \rho>3 \qquad \text{and} \qquad   \tau \in W^{k-1,2}_{-2-\varepsilon}(M^3),
    \qquad \varepsilon>0.
$$
Then, for every $ 0<\eta<\min\{\varepsilon,\rho-3,1\},$ there exist constants $\{c_i\}_{i=1}^3$ and some $R>1$ such that, on the
asymptotic end,
\begin{equation}\label{eq: expansion X upto O(r^-1)}
    X^{i}(x)
    +
    \frac{1}{32 \pi |x|}\,
    c_j\left(7\delta^{ij}+\frac{x^ix^j}{|x|^2}\right)
    \in
    W^{k,2}_{-1-\eta}
    \bigl(\mathbb{R}^3\backslash\overline{B_R(0)}; \R^{3}\bigr).
\end{equation}
Here the components are taken with respect to the coordinates
$\{x^i\}_{i=1}^3$ associated with $\Phi_x$.
\end{corollary}
\begin{proof}
Firstly, let us recall from the momentum constraint (\ref{eq: ECEIntro}) and the York decomposition (\ref{YorkDecompIntro}) that $X$ satisfies: 
\begin{align}\label{eq: X-MomentumEq.2}
\Delta_{g,\mathrm{conf}}X=\frac{2}{3}d\tau +j.
\end{align} 
Then, Proposition \ref{prop: first improvement} grants that $X\in W^{k,2}_{-\sigma}(M)$, and thus \cite[Propositions 3.4(d) and 3.5]{bieri2025asymptotically} grant the stated asymptotic expansion.
\end{proof}

It will be useful for later purposes to compute $\pounds_{g,\mathrm{conf}}X$ from (\ref{eq: expansion X upto O(r^-1)}), a result which we record below.
\begin{corollary}\label{cor: expansion  L_g,conf X upto O(r^-2)}
Under the same assumptions as in Corollary \ref{thm: first bootstrap}, $\pounds_{g, \mathrm{conf}}X$ has the asymptotic expansion 
    \begin{equation}\label{eq: expansion L_g,conf X upto O(r^-2)}
    (\pounds_{g,\mathrm{conf}} X)_{ij} + \frac{3}{16 \pi} \left(-\frac{(c_jx_i + c_ix_j)}{|x|^3} + \frac{(c\cdot x)}{|x|^3} \left(\delta_{ij} - \frac{x_ix_j}{|x|^2}\right)\right) \in W^{k-1,2}_{-2-\eta}(\mathbb{R}^3\backslash\overline{B_R(0)}).
\end{equation}

\end{corollary}

\medskip
The preceding analysis gives an asymptotic expansion for the vector field $X$
in the setting of general AE manifolds. The leading term is an
$|x|^{-1}$-term with three independent coefficients, and
these constants encode the longitudinal contribution to the linear momentum, as
will be shown in Proposition \ref{prop: linear momentum carrier}. To refine this
expansion, it is useful to recognize the leading term as the contribution of the
Euclidean fundamental solution of the conformal vector Laplacian. We therefore
introduce the Green function of
$\Delta_{g_{\mathbb E^3},\mathrm{conf}}$. This will allow us, under the
additional assumption of asymptotic Schwarzschildianness, to compute the next
order terms in the expansion of $X$, including the constants which carry the
longitudinal contribution to the angular momentum.

\begin{definition}\label{def: greens function}
Let us consider the partial differential operator $\Delta_{g_{\mathbb{E}^3},\textrm{conf}}:C^{\infty}(\mathbb{R}^3;\mathbb{R}^3)\to C^{\infty}(\mathbb{R}^3;\mathbb{R}^3)$. A Green function for $\Delta_{g_{\mathbb{E}^3},\mathrm{conf}}$ is given by a regular distribution $G\in L^1_{loc}(\mathbb{R}^3\times \mathbb{R}^3;\mathrm{End}(\mathbb{R}^3))$ such that:
\begin{align}\label{eq: GreenFunctDefn}
\varphi (x)=\int_{\mathbb{R}^3}G(x,y)\cdot\Delta_{g_{\mathbb{E}^3},\textrm{conf}}\varphi(y)dy, \:\: \forall\:\: \varphi\in C_0^{\infty}(\mathbb{R}^3;\mathbb{R}^3).
\end{align}
\end{definition}

We now present the following result concerning existence and uniqueness of a Green function for $\Delta_{g_{\mathbb{E}^3},\textrm{conf}}$.

\begin{proposition}\label{PropGreenFunction}
The function $G:\mathbb{R}^3\times \mathbb{R}^3\backslash D \to \mathrm{End}(\mathbb{R}^3)$, $D=\{(x,y)\in \mathbb{R}^3\times \mathbb{R}^3\: :\: x=y\}$, given by:
\begin{align}\label{eq: GreenFunction}
G(x,y)=-\frac{1}{32\pi |x-y|}\Big(7\mathrm{Id}+\frac{(x-y)\otimes (x-y)}{|x-y|^2}\Big)
\end{align}
is a Green function for $\Delta_{g_{\mathbb{E}^3},\textrm{conf}}$. Moreover, if $\tilde{G}$ is a Green function such that $|\tilde{G}(x,\cdot)|=o(1)$ as $|y|\to\infty$, then $\tilde{G}(x,y)=G(x,y)$.
\end{proposition}

\begin{proof}
    We fix $x \in \R^{3}$ and write $z := y-x$, and the unit normal $n := \frac{z}{|z|}$. Let us denote  by $\mathcal{G}_j:\mathbb{R}^3\times \mathbb{R}^3\backslash D\to \mathbb{R}^3$, $(x,y)\mapsto (\mathcal{G}_j(x,y) := G_{ji}(x,y))_{i=1}^3$ the \emph{column} vectors of the Green function. A direct computation gives for $y \neq x:$
    \begin{equation}\label{eq: conformal lie derivative greens}
        \bigl(\pounds_{g_{\mathbb E^3},\mathrm{conf},y}\mathcal G_j\bigr)_{i\ell} =  -\frac{3}{16\pi |z|^3}\left(\delta_{i\ell}z_j-\delta_{ij}z_\ell -\delta_{\ell j}z_i -\frac{z_i z_j z_\ell}{|z|^2}\right),
    \end{equation}
    where we denote by $_{,y}$ the differentiation with respect to $y.$
    One also finds that $\Delta_{\mathbb E^3,\mathrm{conf},y}\mathcal G_j=0$ for $y\neq x$. It can be checked by direct computation and integration by parts that \eqref{eq: GreenFunction} is a Green function according to Definition \ref{def: greens function}.
Concerning the uniqueness claim, denoting by $\mathcal{G}_{j},\tilde{\mathcal{G}}_j$ the column vectors of the Green function, by (\ref{eq: GreenFunctDefn}) we have that:
\begin{align*}
\Delta_{g_{\mathbb{E}^3},\textrm{conf},y}(\mathcal{G}_{j}-\tilde{\mathcal{G}}_j)=0 \;\text{as distributions}\;\Longrightarrow \;(\mathcal{G}_{j}-\tilde{\mathcal{G}}_j)(x,\cdot)\in C^{\infty}(\mathbb{R}^3),
\end{align*}
by elliptic regularity. Moreover, if $(\mathcal{G} -\tilde{\mathcal{G}})(x,\cdot)=o(1)$ as $|y|\to\infty$, and then Proposition \ref{prop: first improvement} grants that $(G-\tilde{G})(x,\cdot)\in W^{k,2}_{-\sigma}(\mathbb{R}^3)$ for all $k\in \mathbb{N}$ and $\sigma\in (0,1)$. Then, by \cite[Theorem 4.6]{MaxwellRoughAE} $(\mathcal{G}-\tilde{\mathcal{G}})(x,\cdot)\equiv 0$.
\end{proof}

Let us now present the the following technical lemma from Nirenberg and Walker in \cite[Lemma 2.2]{NirenbergWalker}, which will be key in order to improve the expansion of Corollary \ref{thm: first bootstrap}:
\begin{lemma}\label{NirenbergWalkerLemma}
Let $\Omega\in C^{\infty}(\mathbb{R}^3\backslash\{0\})$ which does not vanish identically, is homogeneous of degree zero, and which satisfies
\begin{align*}
\int_{\mathbb{S}^2}\Omega(x)d\omega=0,
\end{align*}
where $d\omega$ is the standard volume element of the unit $2$-sphere. For a real number $a\in \mathbb{R}$, consider the function
\begin{align*}
K(x,y)=\frac{\Omega(x-y)}{|x|^a|x-y|^3|y|^{-a}}.
\end{align*}
The integral operator
\begin{align*}
Ku(x)=\int_{\mathbb{R}^3}K(x,y)u(y)dy
\end{align*}
is a bounded operator on $L^p(\mathbb{R}^3)$ if and only if $-\frac{3}{p'}<a<\frac{3}{p}$.
\end{lemma}

We have now all the necessary tools to present a precise expansion for the vector field $X$ in the York-decomposition of $K$ given by (\ref{YorkDecompIntro}):

\begin{proposition}\label{prop: second bootstrap}
    Let $\mathcal{I} = (M^{3},g,K,\mu,j)$ be a smooth $AS_k(m,\varepsilon,\Phi_x)$ initial data set. Assume that
    \begin{equation*}
        \tau\in W^{k-1,2}_{-3-\varepsilon}(M),
    \qquad
    j\in W^{k-2,2}_{-4-\varepsilon}(M),
    \end{equation*}
    for some $\varepsilon \in (0,1)$ and $k\geq 2,$ and that the vector field $X$ in the York decomposition of $K$ satisfies $X = o(1)$ as $|x| \to \infty$. Then, there exists a vector $c \in \R^{3}$, a matrix $d \in \R^{3\times 3}$, and $R >1$ such that on the asymptotic end, the following expansion holds:
\begin{equation}\label{eq: X expansion r^-2}
    \begin{aligned}
    X(x) &- \Gamma(x)\cdot c + \frac{9m}{128\pi |x|^2} \left( \frac{9}{2}c + \frac{(c\cdot x)x}{|x|^2}\right) + D\Gamma(x)\odot d \in W^{k,2}_{-2-\varepsilon}(\R^{3} \setminus B_{R}(0)).
    \end{aligned}
\end{equation}
Here, $\Gamma(x):=G(x,0),$ where $G$ is the Euclidean Green's function from Proposition
\ref{PropGreenFunction}, and $A\odot B=\sum_{i,j}A_{ij}B_{ij}$ denotes the canonical scalar product for $A,B\in \mathbb{R}^{3\times 3}$. 
\end{proposition}

\begin{proof}
    From the momentum constraint \eqref{eq: ECEIntro}, the York decomposition \eqref{YorkDecompIntro} and our hypothesis on $j$ and $\tau$, $X$ satisfies
    \begin{equation*}
        \gVecLap X \in W^{k-2,2}_{-4-\varepsilon}(M^{3}).
    \end{equation*}
    In particular, Corollary \ref{thm: first bootstrap} applies. Thus, there exists some $c\in \R^{3}$ such that $X - \Gamma \cdot c \in W^{k,2}_{-2-\varepsilon}\left(\R^{3}\setminus \overline{B_{R}(0)}\right)$. Now, let $\chi $ be a cut off function supported in the end of $M^{3}$ and equal to one in a neighbourhood of infinity, and set $\bar X := \chi X$. Since in a neighbourhood of infinity we have $g(\partial_{x^i},\partial_{x^j})=\left(1+\frac{2m}{|x|}\right)\delta_{ij}+O_{k}(|x|^{-1-\varepsilon})$ as $|x|\to\infty$, let us consider the translated problem to $\mathbb{R}^3\backslash \overline{B_R(0)}$ for $R>>1$, where we define the Schwarzschild metric $(g_{Sc})(\partial_{x^i},\partial_{x^j})=\left(1+\frac{m}{2|x|}\right)^4\delta_{ij}$. We rewrite the metric as $g_{Sc}=\varphi^4 \gE $ on $\mathbb{R}^3\backslash \overline{B_R(0)}$, where $\varphi := \left(1 + \frac{m}{2|x|}\right)$. We use the conformal transformation law
    \begin{equation*}
        \Delta_{g_{Sc},\mathrm{conf}}\bar X = \varphi^{-6} \operatorname{div}_{\gE} \left(\varphi^6\mathcal \pounds_{\gE,\mathrm{conf}}\bar X\right).
    \end{equation*}
Then,
\begin{equation*}
(\ScVecLap \bar{X}) =\Delta_{g_ {\mathbb{E}^3},\mathrm{conf}}\bar{X}  - 3m(\pounds_{g_ {\mathbb{E}^3},\mathrm{conf}}\bar{X})(\frac{x}{|x|^3},\cdot)  + O(|x|^{-3})\cdot O(|\pounds_{g_ {\mathbb{E}^3},\mathrm{conf}} \bar{X}|).
\end{equation*}
Since $\bar{X}=O_1(|x|^{-1}) + W^{k,2}_{-1-\varepsilon}( \mathbb{R}^3\backslash \overline{B_R(0)})$ by Corollary \ref{thm: first bootstrap}, then
\begin{equation}\label{eq: Delta_gSc,conf}
\begin{aligned}
(\ScVecLap \bar{X}) = \Delta_{g_ {\mathbb{E}^3},\mathrm{conf}}\bar{X}  - \frac{3m}{|x|^2}(\pounds_{g_ {\mathbb{E}^3},\mathrm{conf}}\bar{X})(\eta,\cdot)  + W^{k-2,2}_{-4-\varepsilon}( \mathbb{R}^3\backslash \overline{B_R(0)}),
\end{aligned}
\end{equation}
where $\eta = \frac{x}{|x|}$. 
By Corollary \ref{thm: first bootstrap} and Proposition \ref{PropGreenFunction}, the leading terms of $X$ in \eqref{eq: expansion X upto O(r^-1)} comprise linear combinations of columns of the Green function $\mathcal{G}_j$ for $\Delta_{g_ {\mathbb{E}^3},\mathrm{conf}}$. Thus, using (\ref{eq: conformal lie derivative greens}) we may compute $c^j(\pounds_{g_ {\mathbb{E}^3},\mathrm{conf}}\mathcal{G}_j)(\eta,\cdot)$ and obtain from \eqref{eq: Delta_gSc,conf} and our general hypotheses that:
\begin{equation}\label{eq: Del X-Expansion.1}
    \begin{aligned}
       (\Delta_{g_ {\mathbb{E}^3},\mathrm{conf}} \bar{X})_j = - \frac{9m}{16\pi|x|^4}\left( c_j +  \frac{(c \cdot x )\: x^j}{|x|^2} \right) + W^{k-2,2}_{-4-\varepsilon}( \mathbb{R}^3\backslash \overline{B_R(0)}).
    \end{aligned}
\end{equation}
We now aim to find a vector field $V \in C^{\infty}(\R^{3} \setminus \lbrace0\rbrace; \R^{3})$ satisfying 
\begin{equation}\label{eq: Delta V}
     (\Delta_{g_ {\mathbb{E}^3},\mathrm{conf}} V)_j = - \frac{9m}{16\pi|x|^4}\left( c_j +  \frac{(c \cdot x )\: x^j}{|x|^2} \right).
\end{equation}
The right hand side of the above expression decays at an \emph{exceptional order} and one cannot directly use abstract Fredholm theory to grant existence of a solution. 
Let $P_{c} \in C^{\infty}(\R^{3} \setminus \lbrace{0\rbrace} ; \R^{3} )$ be defined by:
\begin{equation*}
    P_{c} :=\frac{1}{8|x|^2}\left( \frac{9}{2} c + \frac{c\cdot x}{|x|^2} x\right).
\end{equation*}
A direct computation gives
\begin{equation*}
    \Delta_{g_ {\mathbb{E}^3},\mathrm{conf}} P_{c}= \frac{1}{|x|^4}\left( c + \frac{c \cdot x}{|x|^2}x \right).
\end{equation*}
Thus, the leading source in \eqref{eq: Del X-Expansion.1} can be removed by the subtraction of the vector field 
\begin{equation*}
    V := -\frac{9m}{16\pi}P_{c}.
\end{equation*}
Then, we may use \eqref{eq: Del X-Expansion.1} and the same cut-off function $\chi$ as in the beginning of the proof to grant that
\begin{align}\label{X-Expansion.2}
\Delta_{g_ {\mathbb{E}^3},\mathrm{conf}}(\bar{X}-\chi V)= F\in W^{k-2,2}_{-4-\varepsilon}( \mathbb{R}^3).
\end{align}
We now define $W:= \bar{X}-\chi V$ and look for an asymptotic expansion for it. The first step in this analysis is to grant a Green's representation formula for $W$ under the given conditions. Since $W\in W^{k,2}_{-\gamma}(\mathbb{R}^3)$ with $\gamma>0$, it follows by the analysis of \cite[Lemma 5.1]{CB-C} and the subsequent discussion in this reference concluding in \cite[Equation (5.1)]{CB-C} that:
\begin{equation}\label{eq: integral W_j}
    W(x) = \int_{\R^3} G(x,y)\cdot F(y)dy,
\end{equation}
indeed holds.\footnote{Comparing with \cite[Equation (5.1)]{CB-C}, we note that the convention for the weight parameter in that reference is slightly different than ours, and thus that the hypothesis $u\in L^2_{\delta}$ with $\delta>-\frac{n}{2}$ corresponds to $u\in L^2_{\gamma}$ with $\gamma<0$ under our conventions.} 

Aiming to understand the asymptotics of $W$ as $|x|\to\infty$, we consider some $R>1$ and let $|x|>2R$. Then, we expand $G(x,y)\in C^{\infty}\left(\mathbb{R}^3\times\mathbb{R}^3\setminus D\right)$ for the fixed $x$ about $y=0:$
\begin{align}\label{eq: GreensExpansion}
G(x,y)=G(x,0) - D_xG(x,0)\cdot y + R_x(y)\cdot (y,y).
\end{align}
with
\begin{align*}
R_x:\mathbb{R}^3\backslash\{x\}\to L(\mathbb{R}^3\times \mathbb{R}^3;\mathbb{R}^3),
\end{align*}
where $L(\mathbb{R}^3\times \mathbb{R}^3;\mathbb{R}^3)$ denotes the space of multi-linear maps on $\mathbb{R}^3\times\mathbb{R}^3$ with values in $\mathbb{R}^3$. Moreover, this Taylor remainder admits the representation:
\[
R_x(y)=\int_0^1 (1-t)D^{2}_{y}G(x,ty)dt.
\]

Let us first notice that $|y|^{j}|F|\in L^1(\mathbb{R}^3)$ for $0\leq j\leq 1\leq  k-1$ follows by Cauchy-Schwartz:
\begin{align*}
\int_{\mathbb{R}^3}|y|^{j}|F(y)|dy
&\leq C\Vert \sigma^{-\frac{3}{2}-\varepsilon}\Vert_{L^2(\mathbb{R}^3)}\Vert F\Vert_{L^2_{-4-\varepsilon}(\mathbb{R}^3)} \: \: \forall\: \: 0\leq j\leq 1\leq  k-1,
\end{align*} 
for a fixed constant $C>0$, and where $\sigma^{-\frac{3}{2}-\varepsilon}\in L^2(\mathbb{R}^3)$ is granted by
\begin{align*}
\int_1^{\infty}r^{-1-2\varepsilon}dr=\frac{1}{2\varepsilon}.
\end{align*}
Therefore, (\ref{eq: integral W_j})-(\ref{eq: GreensExpansion}) imply that $(R_x(y)\cdot(y,y))\cdot F(y) \in L^1(\mathbb{R}^3,dy)$, and we now aim to obtain precise asymptotics for $W$ using (\ref{eq: integral W_j})-(\ref{eq: GreensExpansion}) and following closely arguments contained in \cite[Theorem 2.1]{NirenbergWalker}. Thus, let us start by considering:
\begin{align}\label{NW.1}
\begin{split}
\mathcal{R}(x)&:= \int_{\mathbb{R}^3}(R_{x}(y)\cdot (y,y)))\cdot F(y) dy\\
&= \int_0^1(1-t)\left\{\int_{\mathbb{R}^3} (D^2_xG(x,ty)\cdot(y,y))\cdot F(y)dy \right\}dt,\\
&=\int_0^1(1-t)t^{-5}\left\{\int_{\mathbb{R}^3} (D^2_xG(x,y)\cdot(y,y))\cdot F(\sfrac{y}{t})dy \right\}dt.
\end{split}
\end{align}
Knowing explicitly $G(x,y)$ from (\ref{eq: GreenFunction}), we may write it as $G(x,y)=\Gamma(x-y)$ and rewrite:
\begin{align*}
D^2_yG(x,y)=\frac{|x-y|^3D^2_x\Gamma(x-y)}{|x-y|^3}=\frac{\Omega(x-y)}{|x-y|^3},
\end{align*}
where we have defined $\Omega\in C^{\infty}(\mathbb{R}^3\backslash\{ 0 \} )$ by $\Omega(x) :=|x|^3D^2\Gamma(x)$. It follows straightforwardly that $\Omega$ is homogeneous of degree zero, while it also follows from direct computation that
\begin{align*}
\int_{\mathbb{S}^2}\Omega(x)d\omega =0.
\end{align*} 
Let us the consider the kernel
\begin{align}
K(x,y) := \frac{\Omega(x-y)}{|x|^{-\frac{1}{2}-\varepsilon}|x-y|^{3}|y|^{\frac{1}{2}+\varepsilon}},
\end{align}
which by Lemma \ref{NirenbergWalkerLemma} maps continuously $L^2(\mathbb{R}^3)\to L^2(\mathbb{R}^3),$ as $\varepsilon<1.$ Then, let us rewrite the inner integral in the last line of (\ref{NW.1}) as  
\begin{align}\label{NW.2}
\int_{\mathbb{R}^3} (D^2_xG(x,y)\cdot(y,y))\cdot F(\sfrac{y}{t})dy=|x|^{-\frac{1}{2}-\varepsilon}\int_{\mathbb{R}^3} (K(x,y)\cdot(y,y))\cdot |y|^{\frac{1}{2}+\varepsilon}F(\sfrac{y}{t})dy.
\end{align}
Since $|y|^2|y|^{\frac{1}{2}+\varepsilon }F=|y|^{-(-4-\varepsilon+\frac{3}{2})}F\in L^2(\mathbb{R}^3)$ by hypothesis, then  Lemma \ref{NirenbergWalkerLemma} grants that
\begin{align}\label{NW.3}
\left\Vert \int_{\mathbb{R}^3} (K(x,y)\cdot(y,y))\cdot |y|^{\frac{1}{2}+\varepsilon}F(\sfrac{y}{t})dy\right\Vert_{L^2(\mathbb{R}^3)}\leq C \Vert |y|^{\frac{5}{2}+\varepsilon}F(\sfrac{y}{t}) \Vert_{L^2(\mathbb{R}^3)},
\end{align}
for  fixed constant $C>0$. Then, (\ref{NW.1})-(\ref{NW.3}) grant that:
\begin{align*}
\Vert |x|^{\frac{1}{2}+\varepsilon}\mathcal{R}\Vert_{L^2(\mathbb{R}^3)}&\leq C\int_0^1t^{-5}\Vert |y|^{\frac{5}{2}+\varepsilon}F(\sfrac{y}{t}) \Vert_{L^2(\mathbb{R}^3)}dt,\\
& \leq C\Vert |y|^{\frac{5}{2}+\varepsilon}F(y) \Vert_{L^2(\mathbb{R}^3)} \int_0^1t^{-5}t^{4+\varepsilon}dt\\
&\leq C\Vert F \Vert_{L^2_{-4-\varepsilon}(\mathbb{R}^3)} .
\end{align*}
That is, there is a fixed constant $C>0$, independent of $W$, such that $\Vert \mathcal{R}\Vert_{L^2_{-2-\varepsilon}(\mathbb{R}^3)}\leq C'\Vert F \Vert_{L^2_{-4-\varepsilon}(\mathbb{R}^3)}$. Using this information together with \eqref{eq: GreensExpansion} in
\eqref{eq: integral W_j}, we find that
\begin{equation}\label{NW.4}
    W(x)-\Gamma(x)\cdot c' + D\Gamma(x)\odot d
    =
    \mathcal R(x)
    \in L^2_{-2-\varepsilon}(\mathbb R^3),
\end{equation}
where
\begin{equation*}
   c' :=\int_{\mathbb R^3}F(y)\,dy\in\mathbb R^3, \quad \text{and} \quad  d_{ik}:=\int_{\mathbb R^3} y^i F^k(y)\,dy.
\end{equation*}
In order to improve the regularity of the remainder, let us simply notice that (\ref{X-Expansion.2})-(\ref{NW.4}) imply that 
\begin{align*}
\mathcal{R}\in L^2_{-2-\varepsilon}(\mathbb{R}^3) \text{ and } \Delta_{g_{\mathbb{R}^3},\mathrm{conf}}\mathcal{R}\in W^{k-2,2}_{-4-\varepsilon}(\mathbb{R}^3)\Longrightarrow \mathcal{R}\in W^{k,2}_{-2-\varepsilon}(\mathbb{R}^3),
\end{align*}
where the last implication follows by first applying local elliptic regularity to upgrade $\mathcal{R}\in L^2_{-2-\varepsilon}(\mathbb{R}^3)\cap W^{k,2}_{loc}(\mathbb{R}^3)$ and then \cite[Theorem 6.1]{CB-C} to obtain the asymptotic control. Thus, we improve (\ref{NW.4}) to
\begin{equation}\label{eq: W expansion}
W(x)-\Gamma(x)\cdot c' + D \Gamma(x)\odot d\in W^{k,2}_{-2-\varepsilon}(\mathbb{R}^3).
\end{equation}
It remains to identify the coefficient $c'$. Since $V = O(|x|^{-2})$, the first-order expansion of $X$ implies
\begin{equation*}
    W - \Gamma \cdot c \in W^{k,2}_{-1-\varepsilon}(\R^{3}).
\end{equation*}
Comparing this with \eqref{eq: W expansion} gives
\begin{equation*}
    \Gamma \cdot (c - c') \in W^{k,2}_{-1-\varepsilon}(\R^{3}).
\end{equation*}
Since $\Gamma \cdot a$ for $a \in \R^{3}$ has a non trivial $|x|^{-1}$ term except when $a = 0$, we establish that $c = c'$. Finally, since $W = \bar X - \chi V$ and $\chi =1$ near infinity, we obtain \eqref{eq: X expansion r^-2} which finishes the proof.
\end{proof}

\begin{remark}\label{rmk: anisotropic mass}The result can be extended to metrics of more general structure than leading order spherical symmetry, e.g. with anisotropic mass $$g_{ij}=\delta_{ij}+\frac{m_{ij}}{|x|}+O(|x|^{-1-\varepsilon}),$$ by an involved approach
    similar to the proof of Proposition \ref{prop: second bootstrap}, where one has to take care of the exceptional order obstructions.
\end{remark}

Finally, all the above implies an asymptotic expansion for the longitudinal part of $K$ in our initial data set, where the amount of terms in the expansion depends on the initial decay given in Corollary \ref{thm: first bootstrap} and Propsition \ref{prop: second bootstrap}.

\begin{corollary}\label{Coro-LXExpansion}
    Assume we are in the setting of Proposition \ref{prop: second bootstrap}. Then, 
    \begin{equation}\label{eq: expansion L_g,conf X upto O(r^-3)}
\begin{split}
\pounds_{g,\mathrm{conf}}X_{ij}
=
\frac{3}{16\pi}\bigg(
&\frac{c_jx_i+c_ix_j}{|x|^3}
-\frac{c\cdot x}{|x|^3}
\left(
    \delta_{ij}-\frac{x_ix_j}{|x|^2}
\right) \\
&-\frac{m(c_jx_i+c_ix_j)}{|x|^4}
+\frac{m(c\cdot x)}{|x|^4}
\left(
    \delta_{ij}-\frac{x_ix_j}{|x|^2}
\right) \\
&+\frac{d^i_j+d^j_i}{|x|^3}
-\frac{3(d^k_jx_i+d^k_ix_j)x_k}{|x|^5}
+\frac{(d^i_kx_j+d^j_kx_i)x_k}{|x|^5} \\
&-\frac{d_{kl}x^kx^l}{|x|^5}
\left(
    -3\delta_{ij}
    +\frac{5x_ix_j}{|x|^2}
\right)
-\frac{\operatorname{tr}d}{|x|^3}
\left(
    \delta_{ij}
    -\frac{x_ix_j}{|x|^2}
\right)
\bigg)
+\mathcal R_{ij},
\end{split}
\end{equation}
where $\mathcal R\in W^{k-1,2}_{-3-\varepsilon} \bigl(\mathbb R^3\setminus\overline{B_R(0)}\bigr).$

\end{corollary}

\begin{proof}
   By Proposition \ref{prop: second bootstrap}, on the asymptotic end we have the expansion \eqref{eq: X expansion r^-2}. For the Schwarzschild metric $g_{Sc} = \varphi^{4}\gE$, the conformal lie derivative satisfies 
     \begin{equation*}
        \pounds_{g_{sc},\mathrm{conf}}X = \varphi^{4}\pounds_{\gE,\mathrm{conf}}X 
    \end{equation*}
 Moreover, since $g \in AS_{2}(m,\varepsilon)$, replacing $g_{sc}$ by $g$ changes the above expression only by an additional term in $W^{k-1,2}_{-3-\varepsilon}(\R^{3} \setminus \overline{B_{R}(0)};\R^{3})$. Then, a direct computation leads to the expansion \eqref{eq: expansion L_g,conf X upto O(r^-3)}.
\end{proof}
Note that the first terms of the above expansion at order $|x|^{-2}$ are all parity odd, and since we chose an asymptotically spherically symmetric metric we find that the terms at the order $|x|^{-3}$ containing $m$ are also parity odd. The rest of the order $|x|^{-3}$ terms are parity even.

\subsection{Longitudinal contributions to the $ADM$ charges}\label{SectionMomentaCarriers}
In this section, we show that particular constants seen in \eqref{eq: expansion L_g,conf X upto O(r^-3)} are carriers of the conserved quantities of linear and angular momentum.
We denote the ADM linear and angular momentum contributed by the longitudinal part as
\begin{align}
    (P_{\mathrm{long}})_{j} &:=   \frac{1}{8 \pi} \mathrm{lim}_{r \rightarrow \infty} \int _{\mathbb{S}^2_{r}}\pounds_{g,\mathrm{conf}}X\left(Y_j,\nu\right) \; d\mu_{\mathbb{S}^{2}_{r}},\label{eq: P-long expression}\\
    (J_{\mathrm{long}})_j &:= \frac{1}{8\pi}\mathrm{lim}_{r\rightarrow \infty}\int_{\mathbb{S}^{2}_r}\pounds_{g\mathrm{conf}}X\left(Y^{rot}_j, \nu\right)\;d\mu_{\mathbb{S}^2_{r}},\label{eq: J-long expression}
\end{align}
respectively, where as before $Y_j$ is the Euclidean Killing vector field corresponding to translations, i.e., $Y_j = \frac{\partial}{\partial x^{j}},$ and $Y^{rot}_k =   \varepsilon_{kij}x^i\partial_{x^j},$ to rotations, where $\varepsilon_{kij}$ is the alternating Levi-Civita symbol.

Then, the constants in the expansions $\eqref{eq: expansion L_g,conf X upto O(r^-2)}$ and $\eqref{eq: expansion L_g,conf X upto O(r^-3)}$ are related to $P_{\mathrm{long}}$ and $J_{\mathrm{long}}$ as follows. 

\begin{proposition}\label{prop: linear momentum carrier}
    Under the assumptions of Corollary \ref{thm: first bootstrap} with $k\geq 3,$ we have 
    \begin{align}\label{eq: P-long c}
    (P_{\mathrm{long}})_{j} = \frac{c_j}{8\pi}
\end{align}
    for the constants $c_i$ in the expansion \eqref{eq: expansion L_g,conf X upto O(r^-2)}.
Moreover, under the assumptions of Proposition \ref{prop: second bootstrap},
    \begin{equation}\label{eq: J-long d}
    (J_\mathrm{long})_{k} = \frac{1}{16\pi}\varepsilon_{ijk}(d_{ij}-d_{ji}),
\end{equation}
for the constants $d_{ik}$ in \eqref{eq: expansion L_g,conf X upto O(r^-3)}. 
\end{proposition}
\begin{proof}
From Eq. \eqref{eq: expansion L_g,conf X upto O(r^-2)}, we notice that only the terms of order $O(|x|^{-1})$ contribute to \eqref{eq: P-long expression}. The contributing longitudinal terms have even parity overall. The integrand above is then:
\begin{align*}
   \pounds_{g,\mathrm{conf}}X_{ij}\frac{x^{i}}{|x|} 
    & =\frac{3}{16\pi}\left( \frac{c_{j}}{|x|^{2}} +\frac{(c\cdot x)x_j}{|x|^4}\right) + O(|x|^{-3})
\end{align*}
Integrating over $S^2_r$ and passing to the limit $r\to \infty$, we find \eqref{eq: P-long c}.

Similarly, the only terms of $\pounds_{g,\mathrm{conf}}X$ in \eqref{eq: expansion L_g,conf X upto O(r^-3)} that will contribute to \eqref{eq: J-long expression} are the terms with the coefficient matrices of $d_{ij}.$ While there are further terms of the order $O(|x|^{-2})$ and $O(|x|^{-3})$ in \eqref{eq: expansion L_g,conf X upto O(r^-3)}, they have odd parity and therefore do not contribute to the above integral. Moreover, only the antisymmetric part of $d_{ij}$ will contribute. Hence, we compute:

\begin{align*}
(J_\mathrm{long})_{k} 
&=
\frac{1}{8\pi}\frac{3}{16\pi}\varepsilon_{ijk}\lim_{r\to\infty}\int_{\mathbb{S}^2_{r}}
\left[
-(d_l^i+d_i^l)\frac{x^l x^j}{|x|^4}
+3\,d_i^a\frac{x_a x^j}{|x|^4}
-\,d_a^i\frac{x_a x^j}{|x|^4}
\right]d\mu_{\mathbb{S}^2_{r}}
\\& = \frac{1}{8\pi}\varepsilon_{ijk}d_{ij} = \frac{1}{16\pi}(d_{ij}-d_{ji}),
\end{align*}
where we omitted terms which integrate to zero. Integrating, we obtain \eqref{eq: J-long d}.
\end{proof}

\begin{remark}
One may use \eqref{eq: P-long c}-\eqref{eq: J-long d} in \eqref{eq: expansion L_g,conf X upto O(r^-3)} to rewrite $\pounds_{g,conf}X$ in terms of $(P_{long},J_{long})$ and compare the resulting expression with \cite{bowen-york1980}, \cite{beig1998generalized}, \cite{york1979kinematics}. One may notice that the expressions in the cited references are especial cases of the general case given in \eqref{eq: expansion L_g,conf X upto O(r^-3)}. Although the extra terms do not contribute to the ADM momenta, they cannot be neglected in a general asymptotic expansion
\end{remark}

\subsection{Estimates on the constants in the expansion of $K$}\label{sec: estimates constants LX}

Below, we show that whenever the sources and $\tau$ decay fast enough, the longitudinal carriers of momenta $c$ and $d$ can be estimated in terms of physical and geometric data.



\begin{proposition}\label{prop: cutoff-conformal KVFs rot}
Let $(M,g)$ be an $AS_{k}(m,\varepsilon,\Phi_x)$ manifold, with $\varepsilon\in(0,1)$ and $k\geq 2$. Fix a smooth cut-off function
$f$ with $f=1$ on $\{|x|\geq R\}$ and $f=0$ on $\{|x|\leq R/2\}$, and set
$Y:=fY^{e}$, $Y^{e}=Y^{e}_{\mathrm{rot}/\mathrm{trans}}$, where $Y^{e}_{\mathrm{rot}/\mathrm{trans}}$ denote, respectively, an Euclidean
rotational or translational Killing vector field. Then, for every
$0<\sigma<\varepsilon$ and any $3<p<\infty$, there exists a unique
$W\in W^{k,p}_{-\sigma}(M^3)$ such that $Z:=Y+W$ solves
$\Delta_{g,\mathrm{conf}}Z=0$. Thus, on the asymptotic end,
$$ Z-Y^{e}\in W^{k,p}_{-\sigma}(M^{3})$$
\end{proposition}

\begin{proof}
Since
$g_{Sc}=\varphi^4\delta$, then $Y^{e}_{\mathrm{rot}}$ is a conformal
Killing vector field of $g_{Sc}$. Hence
$$\pounds_{g_{Sc},\mathrm{conf}}Y^{e}_{\mathrm{rot}}=0, \qquad \ScVecLap Y^{e}_{\mathrm{rot}}=0.$$
On the region $\{|x|> R\}$, where $f=1$, we therefore have
$$ \gVecLap Y=\gVecLap Y^{e}_{\mathrm{rot}}=\left(\gVecLap-\ScVecLap\right)Y^{e}_{\mathrm{rot}}.$$
Since $g-g_{Sc}=O_k(|x|^{-1-\varepsilon})$ and
$Y^{e}_{\mathrm{rot}}=O_{k}(|x|)$, the right-hand side is $O(|x|^{-2-\varepsilon})$.
The terms coming from derivatives of the cut-off $f$ are compactly supported.
Thus, for every $0<\sigma<\varepsilon$,
\begin{align*}
\gVecLap Y\in W^{k-2,p}_{-2-\sigma}(M), \:\: \forall\:\: p<\infty
\end{align*}
By \cite[Theorems 3 and 4]{MaxwellHorizon}, there exists a unique
$W\in W^{k,p}_{-\sigma}(M)$ for any $3<p<\infty$ satisfying
$$\gVecLap W=-\gVecLap Y.$$
Setting $Z:=Y+W$, we obtain
$$\gVecLap Z=\gVecLap Y+\gVecLap W=0.$$
Finally, since $Y=Y^{e}_{\mathrm{rot}}$ on the asymptotic end and $W\in W^{k,p}_{-\sigma}(M)$, we have
$$ Z-Y^{e}_{\mathrm{rot}}\in W^{k,p}_{-\sigma}(M)$$
on the asymptotic end. 

The proof for the case of $Y^e_{\mathrm{trans}}$ runs exactly the same way.
\end{proof}

\begin{remark}\label{prop: cutoff-conformal KVFs}
If $(M^3,g)$ is merely $W^{k,2}_{-\sigma}$-AE with $\sigma\in (0,1)$ and $k\geq 2$, then $\gVecLap Y^e_{\mathrm{trans}} =  \left( \gVecLap - \deltaVecLap \right)Y^e_{\mathrm{trans}}\in W^{k-2,2}_{-2-\sigma}(\mathbb{R}^3\backslash\overline{B_R})$. One may then proceed exactly as above, substituting the appeal to \cite[Theorems 3 and 4]{MaxwellHorizon} by an appeal to \cite[Propositions 4.1 and 4.5]{MaxwellHorizon} to grant the existence of a unique $W\in W^{k,2}_{-\sigma}(M)$ such that $Z:=fY^{e}_{\mathrm{trans}}+W$ satisfies $\gVecLap Z=0$ and $Z-Y^e_{\mathrm{trans}}\in W^{k,2}_{\sigma}(\mathbb{R}^3\backslash\overline{B_R})$.
\end{remark}

We can now prove the following estimates for the momenta carriers of Section \ref{SectionMomentaCarriers}:
\begin{proposition}\label{thm: estimates}
    Let $\mathcal{I} = (M^3,g,K,\mu,j)$ be a smooth initial data set, with $(M^3,g)$ an $AS_{k}(m,\varepsilon,\Phi_x)$, $k\geq 3$, manifold and $j \in W^{k-2,2}_{-4-\varepsilon}$ and $\tau\in W^{k-1,2}_{-3-\varepsilon}$, $\varepsilon>0$. Consider the vector field $X$ in the York decomposition \eqref{YorkDecompIntro} of $K$. 
     Then, the coefficients $c$ and $d$ in the asymptotic expansion of $\pounds_{g, \mathrm{conf}} X$ given in Corollary \ref{Coro-LXExpansion} satisfy the following estimate
    \begin{equation}
        |c^i|+|\varepsilon_{ijk}d^{[jk]}| \leq C\| j + d\tau\|_{L^{2}_{-\rho-4}(M)}, \quad i \in \{1,2,3\}
    \end{equation}
for some $\rho\in (0,1),$ where $C=C(g,\rho)>0$.

\end{proposition}

\begin{proof}
For the proof we employ Prop. \ref{prop: cutoff-conformal KVFs rot}, where we use the translational Euclidean Killing vector fields $\partial_i$ for $c^i$ and the rotational ones $\varepsilon_{ijk}x^j\partial^k$ for $\varepsilon_{ijk}d^{jk},$ respectively. 
The estimates then follow by integrating $j+d\tau$ against the corresponding $Z$ over $M$ and some integrations by parts. Let $Z$ be the vector field constructed in Prop. \ref{prop: cutoff-conformal KVFs rot}. Setting $R$ large enough, we denote $S_R:=\lbrace |x|= R\rbrace$ a sphere of radius $R$ contained in the end of $M$ and which separates $M$ into an interior region $D_R$, with boundary $S_R$, and an exterior one $M\backslash D_R$. We then integrate
\begin{align*}
    \int_{D_R}\langle Z, d\tau +j\rangle\,d\mu_g
    =&\int_{S_R}\pounds_{g, \mathrm{conf}}X(Z,\nu)\,d{\mu^g_{S_R}}-\int_{S_R}\pounds_{g, \mathrm{conf}}Z(X,\nu)\,d{\mu^g_{S_R}}\\
    &+\int_{D_R}\langle\gVecLap Z,X\rangle\,d\mu_g,
\end{align*}
where the last integral vanishes identically, and by Prop. \ref{prop: cutoff-conformal KVFs rot}
\begin{align*}
    \pounds_{g, \mathrm{conf}}Z&=\pounds_{g, \mathrm{conf}}Y+\pounds_{g, \mathrm{conf}}W=O(|x|^{-1-{\varepsilon}}) \text{ as } |x|\to \infty.
\end{align*}
Hence, by the form of $X$ in \eqref{eq: X expansion r^-2} we have
\begin{align*}
    \int_{M}\langle Z, d\tau +j\rangle\,d\mu_g=&\lim_{R\to\infty}\int_{S_R}\pounds_{g, \mathrm{conf}}X(Z,\nu)\,d{\mu^g_{S_R}}.
\end{align*}
The right-hand side of the above expression converges to $c^j$ or $\epsilon_{ijk}d^{ij}$ due to Proposition \ref{prop: linear momentum carrier}, depending on the choice of $Z$, while by the Cauchy-Schwartz inequality:
\begin{align*}
    \bigg|\int_{M}\langle Z, d\tau +j\rangle\,d\mu_g\bigg|\leq \|Z\|_{L^2_{1+\rho}}\|d\tau+j\|_{L^2_{-4-\rho}}\leq C(\rho,g)\|d\tau+j\|_{L^2_{-4-\rho}}
\end{align*}
for some $\rho\in(0,1)$ and $C(\rho,g):=\max_Z \|Z\|_{L^2_{1+\rho}(M)}.$ Summing over all such integrals yields the desired estimate. 
\end{proof}

\begin{remark}\label{Remark:c-estimates}
    We point out that we can obtain the estimate on the constants $c_i$ for $W^{k,2}_{-\sigma}$-AE initial data sets with $k\geq 3$ and $\sigma\in (0,1)$ substituting in the above proof the appeal to Proposition \ref{prop: cutoff-conformal KVFs rot} to an appeal to Remark \ref{prop: cutoff-conformal KVFs rot}, in which case the estimate reads
    \begin{equation}
        |c^i| \leq C\|j + d\tau\|_{L^2_{-\rho-3}(M)}
    \end{equation}
    where $\rho \in (0,1)$.
\end{remark}


\bigskip
We have now all the necessary tools to establish Theorem \ref{ThmB} by simply compiling out results above:

\bigskip
\noindent\emph{Proof of Theorem \ref{ThmB}.} First of all, \eqref{X-BootstrapIntro}-\eqref{X-ExpansionIntro} follow by Proposition \ref{prop: second bootstrap}. Then, if $k\geq 3$, Proposition \ref{prop: linear momentum carrier} grants that the constants $c^i$ and $d_{ij}$ in \eqref{X-ExpansionIntro} are indeed carriers of linear and angular momenta, and finally, also under $k\geq 3$, \eqref{Monta-Estimates} follows by Proposition \ref{thm: estimates}.
\qed

\subsection{TT-carriers of momenta}\label{sec: decay & quantities U^TT}

In the previous section we obtained a multipole expansion for the longitudinal part of $K$.
The goal of this section is to expand on the consequences that this implies for the TT-part and its contribution to the $ADM$ angular momentum. We will see that under some additional decay conditions on $\mu$ and $R_g,$ we can derive additional decay and bounds. However, as will be shown in Section \ref{TT-Section}, this is all that can be expected in terms of control of the TT-part.

We start with following estimate, established by combining estimates of $X$ from the previous section and the Hamiltonian constraint.

\begin{proposition}
Under the assumptions of Corollary \ref{thm: first bootstrap} with $k\geq 3,$ $U$ satisfies the bound
\begin{align}\label{URoughEstimate}
    |U|\leq C \left(\sqrt{|R_g|}+\sqrt{|\mu|} + \frac{\|j+d\tau\|_{L^2_{-\rho-3}(M)}}{|x|^2}+|x|^{-2-\varepsilon}\right)
\end{align}
as $|x|\to\infty$ for a fixed constant $C>0$ .
\end{proposition}

\begin{proof}
We write the Hamiltonian constraint equation in terms of the decomposed parts of the extrinsic curvature $K$,
\begin{align}\label{eq: energy constraint eq for U}
    |U|^2=\frac{2}{3}\tau^2 + R_g-|\pounds_{g,\mathrm{conf}}X|^2-2\langle U,\pounds_{g,\mathrm{conf}}X\rangle-2 \mu.
\end{align}
Note that decay of the full $K$ alone does not necessarily force the different parts in \eqref{YorkDecompIntro} to decay at that same rate, respectively, as cancellations can happen in the trace free part, $$|\overset{\circ}{K}|^2=|\pounds_{g,\mathrm{conf}}X|^2+|U|^2+2\langle \pounds_{g,\mathrm{conf}}X, U\rangle.$$

However, in Section \ref{subsection X} we improved the decay of the longitudinal part of $K$ to $\pounds_{g,\mathrm{conf}}X=O(|x|^{-2}).$ Under our decay assumptions in Corollary \ref{thm: first bootstrap} and the resulting estimates on the constants in Section \ref{sec: estimates constants LX}, we can further provide bounds for $U$ using \eqref{eq: energy constraint eq for U}, which implies
\begin{align*}
    |U|^2&\leq \frac{2}{3}\tau^2+|R_g|+2|\langle U, \pounds_{g,\mathrm{conf}}X\rangle|+2|\mu|\\
    &\leq |R_g|+2|\mu|+2|U||\pounds_{g,\mathrm{conf}}X|+C|x|^{-4-\varepsilon}
\end{align*}
as $|x|\to\infty.$ Using Young's inequality, we can pick an $\epsilon<1$ such that
\begin{align*}
   (1-\epsilon^2) |U_g|^2&\leq |R_g|+2|\mu| +\frac{1}{\epsilon^2}|\pounds_{g,\mathrm{conf}}X|^2+C|x|^{-4-\varepsilon}\\
    &\leq |R_g|+2|\mu|+\frac{C|c|^2}{|x|^4}+C|x|^{-4-\varepsilon},
\end{align*}
where $c^i$ are the constants of the first order terms in \eqref{eq: expansion X upto O(r^-1)} . This finally gives
\begin{align*}
    |U|\leq C\left(\sqrt{|R_g|}+\sqrt{|\mu|}+\frac{\|j+d\tau\|_{L^2_{-\rho-3}(M)}}{|x|^2}+|x|^{-2-\varepsilon}\right)
\end{align*}
for large $|x|$ and another fixed constant $C>0$, and where we have appealed to Remark \ref{Remark:c-estimates} in the last step.







\end{proof}

Equation \eqref{URoughEstimate} shows that the decay of $U$ is primarily ruled by the scalar curvature and energy density, together with the bounds for the longitudinal momentum carriers $c^i$. In the next Section \ref{TT-Section} we will see that we cannot in general estimate it any further.

\begin{remark} 
If $c_i=0$ for all $i=1,2,3$ in $\pounds_{g,\mathrm{conf}}X,$ we have $\pounds_{g,\mathrm{conf}}X=O(|x|^{-3}),$ and so the slowest decay of the second fundamental form is ruled by the decay of the scalar curvature and energy density, $K=O(R_g, \mu).$ If $R_g=O(|x|^{-6})$ as in the Kerr space-time and we are sufficiently close to a maximal and vacuum configuration, we can conclude $K=O(|x|^{-3}),$ consistent with the canonical initial data set in the Kerr space-time. 
\end{remark}

Finally, we will show that under asymptotically Schwarzschildean decay of the metric, the $TT-$part of $K$ has a finite contribution to the ADM-angular momentum.

\begin{proposition}\label{prop: contribution U to AM}
    Assume we are in the setting of Corollary \ref{thm: first bootstrap} with $k\geq 3$ and that additionally either
    \begin{itemize}
        \item[(i)] $g\in AS_{1}(m,\varepsilon,\Phi_x)$ for any $\varepsilon>0$ and $R_g,\mu=O(|x|^{-4}),$
        \item[(ii)]$g\in AS_{{2}}(m,\varepsilon,\Phi_x)$ with $\varepsilon>\frac{1}{3}$ and $\mu=O(|x|^{-3-\varepsilon})$.
    \end{itemize} Then the contribution of $U^{TT}$ to the ADM-angular momentum is finite. 
\end{proposition}

\begin{proof}
    Consider the flux integral in the asymptotic end defined by the TT-part of the extrinsic curvature $K$ and the Killing vector fields corresponding to rotations in $\R^{3}$ denoted by $Y$,
    \begin{align*}
        \int_{\mathbb{S}^2_{r}}U(Y,\nu_{\delta}) \; d\mu_{\delta} =& \int_{\mathbb{S}^2_{r}}U\left(Y, \left(1+O({|x|}^{-1})\right)\nu_{g}\right) \; \left(1+O({|x|}^{-1})\right)d\mu_g\\
        =& \left(1+O({|x|}^{-1})\right)^2\int_{\mathbb{S}^2_{r}}U(Y,\nu_{g}) \; d\mu_{g}  \\
        =& \left(1+O({|x|}^{-1})\right)^2\left(\int_{B_{r}\setminus B_{r_0}} \langle \Div _{g}U , Y\rangle_g + \langle\pounds_{Y}g , U\rangle_g \; d\mu_{g} + \int_{\mathbb{S}^2_{r_{0}}} U(Y,\nu_{g})\; d\mu_{g}\right)
    \end{align*}
Since $U$ is $g$-TT, the first term in the bulk integral identically vanishes. Our decay assumptions from both $(i)$ and $(ii)$ on the metric and the implied decay on $U$ via \eqref{URoughEstimate} imply that the second term in the integrand is $O(r^{-3-\varepsilon})$, leading to $L^{1}$ convergence. Therefore, the left hand side converges as $r \rightarrow \infty$. 
\end{proof}



We can now put together the above results and provide some ready-to-use criteria granting that the ADM angular momentum is well-defined.

\begin{corollary}\label{cor: convergence ADM-AM full K}
    Let $\mathcal{I} = (M,g,K,j,\mu)$ be an initial data set with an asymptotic chart $\Phi_x.$ Assume that
    $X = o(1)$, $j = O_1\left(|x|^{-3-\varepsilon}\right)$ and $\tau = O_{2}\left(|x|^{-3-\varepsilon}\right)$ for some $\varepsilon \in (0,1),$ and that additionally either
    \begin{itemize}
        \item[(i)] $g\in AS_{3}(m,\varepsilon,\Phi_x)$ for any $\varepsilon>0$ and $R_g,\mu=O(|x|^{-4}),$
        \item[(ii)]$g\in AS_{{3}}(m,\varepsilon,\Phi_x)$  with $\varepsilon>\frac{1}{3}$ and $\mu=O(|x|^{-3-\varepsilon})$.
    \end{itemize} Then each of the parts of $K$ in \eqref{YorkDecompIntro} has a finite contribution to the ADM-angular momentum, and in particular the initial data set $\mathcal{I}=(M,g,K,\mu,j)$ has finite ADM-angular momentum. 
\end{corollary}
\begin{proof}
Our hypotheses imply those of Proposition \ref{prop: second bootstrap} with $k\geq 3$, which implies we may apply the second part of Proposition \ref{prop: linear momentum carrier} and conclude that the longitudinal angular momentum carriers are finite. Then, Proposition \ref{prop: contribution U to AM} grants that the TT-carriers are also finite, which together with the fact that
\begin{align*}
    \tau g=\tau g_{\mathbb{E}^3} + O(|x|^{-3-\varepsilon})
\end{align*}
directly implies the claim.
\end{proof}
 
We observe that the behaviour of $X$ and $U$ lead to well-defined angular momentum without any need to assumed RT parity on $K$ a priori. The metric in the assumptions satisfies the weak RT conditions due to Schwarzschildeanness but not the strong ones.

Comparing Corollary \ref{cor: convergence ADM-AM full K} to other common non-parity convergence criteria such as \cite{chrusciel1987angular}, we point out that it targets individual parts of the extrinsic curvature, allowing weaker assumptions ensuring finiteness of the angular momentum.

\section{Proof of Theorem \ref{ThmA}}\label{TT-Section}

In this section we will establish Theorem \ref{ThmA}. In doing so we show that one can prescribe non-trivial TT-tensors on $\mathbb{E}^3$ with rather arbitrary decay and a high degree of freedom. In the context of AE initial data, this allows us to conclude that no amount of decay on matter sources and curvature tensors can force the initial data to be Kerrian, nor to satisfy RT-type parity properties. 

We start with an explicit construction in Euclidean space, and then generalize to initial data sets via the conformal method. For the first part, we will use seed data on the unit sphere $\mathbb{S}^2$ to construct corresponding Euclidean TT-tensors on $\mathbb{R}^3\setminus\lbrace 0\rbrace.$ For this sake, let us consider the radial projection map
\begin{align*}
    \Phi: \mathbb{R}^3\setminus\lbrace 0\rbrace\to \mathbb{S}^2, \qquad x\mapsto \frac{x}{|x|}.
\end{align*}

It can be easily seen that the differential of $\Phi$ identifies global vector fields with corresponding tangent ones to $\mathbb{S}^2$ as depicted in the following lemma.

\begin{lemma}\label{lem: properties dPhi}
    Let $x\in \mathbb{R}^3\setminus\lbrace 0\rbrace.$ The following identities hold:
    \begin{enumerate}[(i)]
        \item $(d\Phi)_x(v)=\frac{\tilde{v}}{|x|}-\frac{(\tilde{v}\cdot x)x}{|x|^{3}}\quad\forall\,v\in T_x\mathbb{R}^3\setminus\lbrace 0\rbrace,\\$
        \item $w\cdot (d\Phi)_x(v)=\frac{1}{|x|}\left(w\cdot\tilde{v}-\frac{(\tilde{v}\cdot x)(w\cdot x)}{|x|^2}\right) \quad \forall\,v,w\in T_x\mathbb{R}^3\setminus\lbrace 0\rbrace,\\$
        \item $w\cdot (d\Phi)_x(v)=0$ if $v\in T_x\mathbb{S}^2_{|x|},\, w\in \left(T_{\frac{x}{|x|}}\mathbb{S}^2\right)^\perp,\\$
        \item  $w\cdot (d\Phi)_x(v)=\frac{w\cdot \tilde{v}}{|x|}=\frac{g_{\mathbb{S}^2}(w,\tilde{v})}{|x|}\quad\forall\, v\in T_x\mathbb{S}^2_{|x|},\, w\in T_{\frac{x}{|x|}}\mathbb{S}^2,\\$
        \item $w\cdot(d\Phi)_x(v)=0 \quad \forall\,w\in \left(T_{\frac{x}{|x|}}\mathbb{S}^2\right)^\perp,\, v\in \left(T_x\mathbb{S}^2\right)^\perp,$
    \end{enumerate}
    where we denote by $\tilde{v}:=P_{x,\frac{x}{|x|}}v$ the parallel transport of a vector $v$ from $x$ to $\frac{x}{|x|}$ along the geodesic ray. In particular, $d\Phi$ vanishes on vectors that are normal to $\mathbb{S}^2_{\frac{x}{|x|}}$.
\end{lemma}

With these properties at hand, for any tensor field $\overline{T}$ on $\mathbb{S}^2,$ its pullback under $\Phi$
\begin{align*}
    T:=\Phi^\ast \overline{T}
\end{align*}
is now defined on all of $\mathbb{R}^3\setminus\lbrace 0\rbrace.$

Finally, we prove some auxiliary computational identities relating these different quantities that will be needed throughout the construction.

\begin{lemma}\label{lem: properties P and nabla}
    Let $\lbrace e_1, e_2\rbrace$ be an orthonormal frame of $\mathbb{S}^2$ around the point $\frac{x}{|x|},$ and $\lbrace E_1, E_2\rbrace,\;E_i:=P_{\frac{x}{|x|},\,x}e_i$ the corresponding parallel transported frame of $\mathbb{S}^2_{|x|}$ around $x.$ Then, for all vector fields $v\in\Gamma\left(T\mathbb{S}^2\right)$ the identity
\begin{align}\label{eq: spherical nabla and P}
    ^{\mathbb{S}^2_{|x|}}\nabla_{E_i}\left(P_{\frac{x}{|x|},\,x}v\right)=\frac{1}{|x|}P_{\frac{x}{|x|},\,x}\left(\,^{\mathbb{S}^2}\nabla_{e_i}v\right)
\end{align}
holds for all $i=1,2.$
\end{lemma}

\begin{proof}
    We consider the radial curve
    \begin{align*}
        \gamma: (0,\infty)\to \mathbb{R}^3, \qquad \gamma(r):=r\frac{x}{|x|}
    \end{align*}
    connecting $\frac{x}{|x|}$ and $x.$ Then, the evolution of the term on the left hand side of \eqref{eq: spherical nabla and P} along $\gamma$ is 
    \begin{align*}
        \nabla_{\gamma'(r)}\left(^{\mathbb{S}^2_{r}}\nabla_{E_i}\left(P_{\gamma(1),\gamma(r)}v\right)\right)&=\sum_{j=1}^2\bigg\langle \nabla_{\gamma'(r)}\left(\nabla_{E_i}\left(P_{\gamma(1),\gamma(r)}v\right)\right),\,E_j\bigg\rangle E_j\\
        &=\sum_{j=1}^2\bigg\langle {}^{\mathbb{S}^2_{r}}\!\nabla_{[\gamma'(r),\,E_i]}\left(P_{\gamma(1),\gamma(r)}v\right),\,E_j\bigg\rangle E_j,
    \end{align*}
since $\nabla_{\gamma'(r)}E_i=0$ and $\nabla_{\gamma'(r)}\left(P_{\gamma(1),\gamma(r)}v\right)=0$ by parallel transport.
Moreover, 
\begin{align*}
    [\gamma'(r),\,E_i]=-\nabla_{E_i}\gamma'(r)=-\frac{E_i(r)}{r}
\end{align*}
by a straightforward computation, so the evolution equation becomes
\begin{align*}
    \nabla_{\gamma'(r)}\left({}^{\mathbb{S}^2_{r}}\!\nabla_{E_i}\left(P_{\gamma(1),\gamma(r)}v\right)\right)&=-\frac{1}{r} {}^{\mathbb{S}^2_{r}}\!\nabla_{E_i}\left(P_{\gamma(1),\gamma(r)}v\right).
\end{align*}
Denoting the tangent vector field by $W(r):={}^{\mathbb{S}^2_{r}}\!\nabla_{E_i}\left(P_{\gamma(1),\gamma(r)}v\right)=W^i(r)E_i,$ this translates to an ODE on the components
\begin{align}\label{eq: ODE nabla P}
    \frac{\mathrm{d}}{\mathrm{d}r} W^i(r)=-\frac{1}{r}W^i(r)
\end{align}
for $i=1,2.$ Together with the fixed value at $1,$ \eqref{eq: ODE nabla P} has the unique solution
    \begin{align*}
    \begin{cases}
        W(r)=\frac{1}{r}W(1),\\
        W(1)=\,^{\mathbb{S}^2}\nabla_{e_i}v, \quad i=1,2.
    \end{cases}
    \end{align*}
    Hence, we obtain the unique solution
    \begin{align*}
        W(r)=\frac{1}{r}W^i(1)E_i=\frac{1}{r}P_{\gamma(1),\,\gamma(r)}\left(W^i(1)e_i\right)=\frac{1}{r}P_{\gamma(1),\,\gamma(r)}\left(W(1)\right),
    \end{align*}
    which concludes the proof.
\end{proof}

\begin{proposition}\label{prop: delta-div T}
Let $\overline{T}$ be a tracefree $(0,2)-$tensor on $\mathbb{S}^2,$ and let $T:=\Phi^\ast \overline{T}.$ Then, for any $w\in T_x(\mathbb{R}^3\backslash\{0\})$ we have
\begin{align*}
     \Div_\delta T\big|_x(w)=\frac{1}{|x|^2}\Phi^{*}(\Div_{\Sph}\bar{T})\big|_x(w)=\frac{1}{|x|^3}\Div_{\mathbb{S}^2}\overline{T}\big|_{\frac{x}{|x|}}\left(\tilde{w}^T\right),
\end{align*}
where $\tilde{w}^T$ denotes the tangential projection to $\mathbb{S}^2$ of $\tilde{w}$ defined as in Lemma \ref{lem: properties dPhi}.
\end{proposition}

\begin{proof}
  Let $\lbrace e_1, e_2, e_3=\eta\rbrace$ be an orthonormal frame around $\frac{x}{|x|}\in\mathbb{S}^2\hookrightarrow\mathbb{R}^3,$ where $\eta:=\frac{x}{|x|}$ is the unit normal. Let $\lbrace E_1, E_2, E_3=V\rbrace,\; E_i:=P_{\frac{x}{|x|},x}e_i$ be the corresponding parallel transported frame around $x.$  For the divergence of $T$ we have for any vector field $w$
  \begin{align}\label{eq: div T main}
      \Div_\delta T(w)=\sum_{i=1}^3\left(\nabla_{E_i}T\right)(E_i, w)=\sum_{i=1}^3\{E_i\left(T(E_i, w)\right)-T\left(\nabla_{E_i}E_i,w\right)-T\left(E_i, \nabla_{E_i}w\right)\},
  \end{align}
We will treat the terms in \eqref{eq: div T main} separately and use the properties of $d\Phi$ presented in Lemma \ref{lem: properties dPhi}.

  For the first term, we have at $x\in\mathbb{R}^3\setminus\lbrace 0\rbrace$
  \begin{align*}
      T_x(E_i, w)&=\overline{T}_{\frac{x}{|x|}}\left(d\Phi_x(E_i), d\Phi_x(w)\right)\\
      &=\frac{1}{|x|^2}\overline{T}_{\frac{x}{|x|}}(e_i,\tilde{w})
  \end{align*}
if $w$ is tangent to $\mathbb{S}^2_{|x|}$ and $i=1,2,$ while it fully vanishes if either $w$ is normal to $\mathbb{S}^2_{|x|}$ or $i=3.$

Hence, the only contribution for the first term in \eqref{eq: div T main} is for tangent $w$ and $i=1,2,$ namely
\begin{align*}
    E_i\left(T(E_i, w)\right)\bigg|_x=\frac{e_i}{|x|^3}\left(\overline{T}(e_i, \tilde{w}^{T})\right)\bigg|_{\frac{x}{|x|}}.
\end{align*}

For the second term, we have 
\begin{equation}\label{eq: div T 1}
\begin{split}
    T_x\left(\nabla_{E_i}E_i,w\right)&=\overline{T}_{\frac{x}{|x|}}\left(d\Phi_x\left(\nabla_{E_i}E_i\right),\,d\Phi_x(w)\right)\\
    &=\frac{1}{|x|}\overline{T}_{\frac{x}{|x|}}\left(d\Phi_x\left(\nabla_{E_i}E_i\right),\,\tilde{w}^{T}\right),
    \end{split}
\end{equation}
For $i=3,$ i.e., $E_i=V,$ we have that $\nabla_VV=0,$ as the radial curves are geodesics.

  Now let $i=1,2$ again. Then,
  \begin{align*}
      d\Phi_x\left(\nabla_{E_i}E_i\right)&=d\Phi_x\left(\,^{\mathbb{S}^2_{|x|}}\nabla_{E_i}E_i\right)=\frac{1}{|x|}P_{x,\frac{x}{|x|}}\left(\,^{\mathbb{S}^2_{|x|}}\nabla_{E_i}E_i\right)=\frac{1}{|x|^{2}}\,^{\mathbb{S}^2}\nabla_{e_i}e_i.
  \end{align*}
The last equality follows from Lemma \ref{lem: properties P and nabla} after applying $P_{x,\frac{x}{|x|}},$ which is the inverse of $P_{\frac{x}{|x|},x}.$ 

By the same reasoning, for the last term in \eqref{eq: div T main} we have $T_x\left(E_3, \nabla_{E_3}w\right)=0$ for all $w,$ and
  \begin{align*}
      T_x\left(E_i, \nabla_{E_i}w\right)=\frac{1}{|x|^3}\overline{T}_{\frac{x}{|x|}}\left(e_i, \,^{\mathbb{S}^2}\nabla_{e_i}\tilde{w}\right)
  \end{align*}
  for $i=1,2$ and $w$ tangent to $\mathbb{S}^2_{|x|}.$ For $i=1,2$ and the normal $V,$ the last term is
  \begin{align}\label{eq: div T 2}
      T_x\left(E_i, \nabla_{E_i}V\right)=\frac{1}{|x|^3}\overline{T}_{\frac{x}{|x|}}\left(e_i, e_i\right),
  \end{align}
as $\nabla_{e_i}\eta=e_i.$ We notice that
\eqref{eq: div T 2} vanishes under summation over $i=1,2$ since $\overline{T}$ is traceless.

  Taking together all the above, we arrive at the spherical divergence via
  \begin{align*}
      \Div_\delta T\big|_x(w)=\frac{1}{|x|^3}\sum_{i=1}^2\left(e_i (\overline{T} (e_i, \tilde{w}^T))-\overline{T} (\,^{\mathbb{S}^2}\nabla_{e_i} e_i, \tilde{w}^T)-\overline{T} (e_i, \,^{\mathbb{S}^2}\nabla_{e_i} \tilde{w}^T)\right)\big|_{\frac{x}{|x|}}
  \end{align*}
 for all vector fields $w,$ which completes the proof.
\end{proof}

Finally, we construct a Euclidean $TT-$tensor of prescribed decay.
\begin{lemma}\label{thm: arbitrary delta-U^TT}
Let 
\begin{equation*}
    \mathcal{E} := \left\{ \alpha \in \mathbb{R}:\ 2 (3-\alpha)^{2} = k(k+1) \ \text{for some } k \in \mathbb{N}_{0}\right\}.
\end{equation*}
For every decay rate $\alpha \in \mathbb{R}\setminus\mathcal{E},$ as well as for the values $\alpha=2$ and $\alpha=3,$ there exists an infinite-dimensional vector space of smooth symmetric $2$-tensors $U^{TT}$ on
$\mathbb{R}^3 \setminus \overline{B_R(0)}$ that are trace-free and divergence-free
with respect to $g_{\mathbb{E}^3}$, and satisfy
$$U^{TT}=O_{\infty}(|x|^{-\alpha}).$$
\end{lemma}

\begin{proof}
Let $\alpha\in\mathbb R$ be a fixed decay exponent, and fix an exterior
region $\mathbb R^3\setminus \overline{B_R(0)}$ for some $R>0$. We denote the Euclidean unit normal to the coordinate spheres by $\eta:=\frac{x}{|x|},$ and the introduce the tensor field $h=g_{\mathbb{E}^3}-\eta\otimes\eta$ which induces the round metric on each sphere.
Let $\bar A$, $\bar w$, $\bar f$ and $\bar H$ be, respectively,
a smooth symmetric tracefree $(0,2)$-tensor field, a smooth $1$-form,
and smooth functions on $\mathbb S^2$. 
We define the corresponding global tensor fields as
\begin{equation*}
A(x):=|x|^{2}\Phi^{*}(\bar{A}), \quad w(x) = |x|\Phi^{*}(\bar w), \quad f(x) = \Phi^{*}(\bar f), \quad H(x) := \Phi^{*}(\bar H),
\end{equation*}
where now we introduced some additional scaling factor.

With these conventions, we consider the following Ansatz on $\mathbb{R}^3\backslash\overline{B_R(0)}$,
\begin{align}\label{eq: U^TT-ansatz}
   U :=\left(A +\frac{H}{2}h + w\otimes \eta^{\flat} +\eta^{\flat}\otimes w+f \eta^{\flat}\otimes \eta^{\flat} \right)|x|^{-\alpha}.
\end{align}
 We first compute the trace. Since $A$ is tangential and $h-$tracefree, we have 
\begin{equation*}
    \trace_{g_{\mathbb{E}^3}}U = |x|^{-\alpha}\left(\trace_{g_{\mathbb{E}^3}} A + \frac{H}{2}\trace_{g_{\mathbb{E}^3}}h + f \right) = |x|^{-\alpha}(H+f).
\end{equation*}
Hence $U$ is tracefree if and only if
\begin{equation}\label{eq: U^TT ansatz cond. 1}
    f = -H.
\end{equation}
Via Prop. \ref{prop: delta-div T} and analogous computations, we now determine the full divergence term by term, using the identities for certain Euclidean derivatives
\begin{equation*}
    \partial_{i}|x| = \eta^\flat_{i}, \qquad \partial_{i}\eta^\flat_{j} = \frac{1}{|x|}h_{ij}, \qquad \partial_{i}h_{jk} = -\frac{1}{|x|}\left( h_{ij}\eta^\flat_{k} + h_{ik}\eta^\flat_{j}\right),
\end{equation*}
along with the fact that all coefficients are radially constant. We obtain the equations 
\begin{align*}
    \Div_{g_{\mathbb{E}^3}}\left(|x|^{-\alpha}A\right)_x(v) &= |x|^{-\alpha-1}\Div_{\mathbb{S}^2}\bar{A}_{\frac{x}{|x|}}(\tilde{v}^T),\\
    \Div_{g_{\mathbb{E}^3}}(|x|^{-\alpha}\frac{H}{2}h)_x(v) 
    &=|x|^{-\alpha-1}\left(\frac{1}{2}d\bar{H}(\tilde{v}^T)\big|_{\frac{x}{|x|}}-H\eta^\flat(v)\right),\\
    \Div_{g_{\mathbb{E}^3}}\left(|x|^{-\alpha}(w \otimes \eta^\flat + \eta^\flat \otimes \omega)\right)(v) 
    &=|x|^{-\alpha-1}\left((3-\alpha)w +\left(\Div_{\mathbb S^2}\bar w\right)\big|_{\frac{x}{|x|}}\eta^\flat\right)(v),\\
    \Div_{g_{\mathbb{E}^3}}(|x|^{-\alpha}\left(f \eta^{\flat} \otimes \eta^{\flat} )\right)(v) &= |x|^{-\alpha-1}(2-\alpha)f\eta^{\flat}(v)
\end{align*}
for all vector fields $v\in\Gamma\left(T\mathbb{R}^3\right).$

As the tangential and normal parts above must vanish separately, this is equivalent to the system of equations on $\mathbb{S}^2,$
\begin{gather}
    \Div_{\mathbb S^2} \bar A+\frac{1}{2}\nabla  \bar H+(3-\alpha) \bar w=0,\label{eq: U^TT cond. 2.1}\\
    \Div_{\mathbb S^2}\bar w-(3-\alpha)\bar H=0,\label{eq: U^TT cond. 2.2}
\end{gather}
where we substituted \eqref{eq: U^TT ansatz cond. 1} in the second line.

Taking the divergence of \eqref{eq: U^TT cond. 2.1} and using \eqref{eq: U^TT cond. 2.2}, we obtain
\begin{equation}\label{eq: U^TT cond. 3}
    \Delta_{\Sph}\bar H + 2(3-\alpha)^2 \bar H = -2\, \Div_{\Sph}\Div_{\Sph}\bar {A}.
\end{equation}

In what follows, we split the analysis of the solvability of equation \eqref{eq: U^TT cond. 3} depending on the values of $\alpha.$

\medskip
\noindent\emph{Case 1: $\alpha\notin\mathcal E$.} By standard elliptic theory, given an arbitrary $\bar A$ there exists a unique solution for $\bar H$ to (\ref{eq: U^TT cond. 3}) provided the operator $\Delta_{\mathbb{S}^2}+2(3-\alpha)^2$ is injective on $C^{\infty}(\mathbb{S}^2)$, and this the case unless $2(3-\alpha)^2$ agrees with an eigenvalue of $-\Delta_{\mathbb{S}^2}$. Thus, if $\alpha \notin \mathcal{E}$, then (\ref{eq: U^TT cond. 3}) admits a unique solution $\bar H\in C^{\infty}(\mathbb{S}^2)$ for every $\bar {A}$.

\medskip
\noindent\emph{Case 2: $\alpha =2$.} In this case, $ 2(3-\alpha)^2=2$ is the first non-trivial eigenvalue of $-\Delta_{\mathbb{S}^2}$ and (\ref{eq: U^TT cond. 3}) becomes 
\begin{equation}\label{eq: U^TT condition alpha=2}
(\Delta_{\mathbb{S}^2}+2)\bar H=-2\,\mathrm{div}_{\mathbb{S}^2}\mathrm{div}_{\mathbb{S}^2}\bar A.
\end{equation}
Define $\mathcal{L} := \Delta_{\mathbb {S}^2} + 2$, which is an elliptic self-adjoint operator on the compact manifold $\mathbb{S}^2$. The Fredholm alternative implies that this
equation is solvable if and only if the right-hand side is $L^2(\mathbb{S}^2)$-orthogonal
to $\ker \mathcal{L}$. Letting $v \in \ker \mathcal{L}$ and integrating against the right hand side of (\ref{eq: U^TT condition alpha=2}) twice by parts, we obtain
\begin{equation}\label{CokerCalculation}
    \int_{\mathbb{S}^{2}} v\;\mathrm{div}_{\mathbb{S}^2}\mathrm{div}_{\mathbb{S}^2}\bar A \:d\mu_{\Sph} = \int_{\Sph} \langle \bar A , \nabla^2_{\Sph}v\rangle_{\Sph} \: d\mu_{\Sph}.
\end{equation}
The kernel of $\mathcal{L}$ is spanned by the first spherical
harmonics,
\begin{equation*}
    \ker \mathcal L
    =
    \operatorname{span}\{x^1|_{\Sph},x^2|_{\Sph},x^3|_{\Sph}\}.
\end{equation*}
Thus any $v\in \ker\mathcal L$ is of the form
\begin{equation*}
    v=a\cdot x|_{\Sph}
\end{equation*}
for some $a\in\mathbb{R}^3$. For such functions, one has the standard identity $\nabla^2_{\Sph}v=-v g_{\mathbb{S}^2}.$ Therefore,
\begin{equation*}
   \int_{\mathbb{S}^{2}} v\;\mathrm{div}_{\mathbb{S}^2}\mathrm{div}_{\mathbb{S}^2}\bar A \:d\mu_{\Sph} = -\int_{\Sph}v \trace_{\Sph}\bar A \; d\mu_{\Sph}=0,
\end{equation*}
since $A$ is $h-$ tracefree by hypothesis. Thus, \eqref{eq: U^TT condition alpha=2} is solvable through the Fredholm alternative with a solution $\bar H\in C^{\infty}(\mathbb{S}^2)$, unique up to $\ker \mathcal{L}$. 

When $\alpha\in \mathbb{R}\backslash\mathcal{E}$ and also in the case $\alpha=2$, after choosing one
solution $\bar H$, we have solved \eqref{eq: U^TT cond. 3} for $\bar H$
in terms of the prescribed trace-free tensor $\bar A$. Then, through equation \eqref{eq: U^TT ansatz cond. 1}, $\bar f$ is fixed in terms of $\bar H,$ granting that $U$ as defined in \eqref{eq: U^TT-ansatz} is trace free. It remains to define $\bar w$ and check that the full divergence-free
system is satisfied. Since $\alpha\neq 3$ in the cases currently under consideration, equation \eqref{eq: U^TT cond. 2.1} uniquely determines
$\bar w$ by 
\begin{equation*}
     \bar w
    =
    -\frac{1}{3-\alpha}
    \left(
        \Div_{\Sph}\bar A+\frac12\nabla_{\Sph}\bar H
    \right).
\end{equation*}
Thus \eqref{eq: U^TT cond. 2.1} is satisfied by construction. It remains
only to verify \eqref{eq: U^TT cond. 2.2}. We consider the divergence of \eqref{eq: U^TT cond. 2.1},
\begin{equation}
    \Div_{\Sph}\Div_{\Sph} \bar A + \frac{1}{2}\Delta_{\Sph}\bar H + (3-\alpha)\Div_{\Sph}\bar w = 0,
\end{equation}
but since $\bar H$ is expressed in terms of $\bar A$ through \eqref{eq: U^TT cond. 3}, this is equivalent to 
\begin{equation}
    -(3-\alpha)^{2} \bar H + (3-\alpha)\Div_{\Sph}\bar w = 0,
\end{equation}
Since $\alpha \neq 3$, we divide the above equation with by $(3-\alpha)$ to conclude that \eqref{eq: U^TT cond. 2.2} is indeed satisfied. With this, we have fixed $\bar w, \bar  H, \bar f$ in terms of arbitrary $\bar A$ and constructed a tensor $U$ that is indeed TT. 

\medskip
\noindent\emph{Case 3: $\alpha =3$.} In this case, we cannot prescribe an arbitrary $\bar A$ and solve for the rest of the fields as we did in the above cases. Indeed, the system of equations \eqref{eq: U^TT cond. 2.1} and \eqref{eq: U^TT cond. 2.2} reduces to 
\begin{equation}\label{eq: U^TT alpha=3 eqns}
    \Div_{\Sph}\bar A + \frac{1}{2}\nabla \bar{H} = 0, \qquad \Div_{\Sph}\bar w = 0.
\end{equation}
The $\bar w$ term has decoupled from the first equation, while the first equation is equivalent to $\Div_{\Sph}\bar A$ being exact. As this is false for generic $\bar{A},$ 
in this case we can not prescribe $\bar{A}$ fully arbitrarily. However, we can still provide an infinite dimensional class of such $\bar{A}.$

For the purpose of the lemma, it suffices to choose admissible free data. Consider arbitrary $\psi, v \in C^{\infty}(\Sph)$ and define 
\begin{equation}
    \bar w := \star_{\Sph}d\psi, \qquad \bar A := \Hess_{\Sph}v - \frac{1}{2}\Delta_{\Sph}v \, h.
\end{equation}
Then $\bar A$ is $h-$tracefree and $\bar w$ coexact. Through the first equation in \eqref{eq: U^TT alpha=3 eqns}, $\bar H$ and hence $\bar f$ are fixed up to an additive constant. We choose 
\begin{equation}
    \bar H := -(\Delta_{\Sph} + 2)v, \qquad \bar f = -\bar H.
\end{equation}
Using the commutation relation on $\Sph$, we obtain
\begin{equation*}
     \Div_{\Sph}
    \left(
        \Hess_{\Sph}v-\frac12(\Delta_{\Sph}v)g_{\mathbb{S}^2}
    \right)
    =
    \frac12\nabla_{\Sph}\Delta_{\Sph}v+\nabla_{\Sph}v.
\end{equation*}
The above equation, along with the co-closedness of $\bar w$, lead to the equations in \eqref{eq: U^TT alpha=3 eqns} being satisfied. 

Since $\psi$ and $v$ are arbitrary smooth functions on $\Sph,$ this construction gives an infinite-dimensional vector space of such tensors for $\alpha=3$. With this, we have proved that there exists an infinite dimensional vector space of smooth symmetric TT-tensors $U$ in $\mathbb{R}^{3}\setminus\lbrace 0\rbrace$ of the form \eqref{eq: U^TT-ansatz}. 
\end{proof}

The Euclidean $TT-$tensors in \eqref{eq: U^TT-ansatz} can be constructed so that they do not satisfy any RT-type parity, something that cannot be restored by admissible asymptotic coordinate changes as defined below:
\begin{definition}[Admissible asymptotic coordinate changes]\label{DefAsymptoticChanges}
Let $\{x^i\}_{i=1}^3$ and $\{y^i\}_{i=1}^3$ be two asymptotic coordinate systems on an AE end, and let $\sigma\in(0,1]$. We say that the change of coordinates $x\mapsto f(x) =: y$ is \emph{admissible of order $\sigma$} if

\begin{equation}\label{eq: decay preserving coord change}
y^i =Q^{ij} x_j+a^i+\xi^i(x),
\end{equation}
where $Q\in O(3)$, $a\in\mathbb{R}^3$, and
$$\xi^i=O_{k+1}(|x|^{1-\sigma}), \; k\geq 2.$$

\end{definition}

\begin{lemma}\label{Lemma-ParityInvariance}
   For any $\alpha\in(\mathbb{R}\setminus\mathcal{E})\cup\lbrace 2,3\rbrace$ such that $\alpha>0$, the tensors from Lemma \ref{thm: arbitrary delta-U^TT} may be constructed without any asymptotic RT-type parity as $|x|\to\infty.$ Moreover, this remains true under any admissible asymptotic coordinate change.
\end{lemma}

\begin{proof}
    We will show that the tensors constructed in \eqref{eq: U^TT-ansatz} can be chosen to have no special parity for any $\alpha >0$. For this, we have to distinguish the different cases for
 $\alpha$ as before.

Consider the case where $\alpha \neq 3$, where the source datum is a freely prescribed tracefree $\bar A$ which fixes all other data. 
Let $p=(1,0,0)$, and let $\gamma(x^1)=(x^1,0,0)$. Along this curve,
\begin{equation*}
\eta^\flat(\partial_{x^2})=\eta^\flat(\partial_{x^3})=0,
\qquad
h(\partial_{x^2},\partial_{x^3})=0.
\end{equation*}
Hence the $h$-term, the mixed $w$-terms, and the
$\eta^\flat \otimes \eta^\flat$-term do not contribute to the
$U_{23}$.
Therefore
\begin{equation*}
    U_{\gamma(x^1)}(\partial_{x^2},\partial_{x^3})
    =
    |\gamma(x^1)|^{-\alpha}
    A_{\gamma(x^1)}(\partial_{x^2},\partial_{x^3}).
\end{equation*}
By definition of $A$ together with
\begin{equation*}
    \frac{\gamma(x^1)}{|\gamma(x^1)|}
    =
    \begin{cases}
    p, & x^1>0,\\
    -p, & x^1<0,
    \end{cases}
\end{equation*}
we obtain
\begin{equation*}
    U_{\gamma(x^1)}(\partial_{x^2},\partial_{x^3})
    =
    |x^1|^{-\alpha}
    \begin{cases}
        a(p), & x^1>0,\\
        a(-p), & x^1<0,
    \end{cases}
\end{equation*}
where $a(q):=\bar A_q(\partial_{x^2},\partial_{x^3})$. By choosing $\bar A$ such that $a(p) \neq \pm a(-p)$, we have that as $|x^1|\to \infty$, $U_{\gamma(x^1)}(\partial_{x^2},\partial_{x^3})\neq \pm U_{-\gamma(x^1)}(\partial_{x^2},\partial_{x^3})$ and hence $U$ has no fixed parity.  

The exceptional case $\alpha =3$ requires a separate parity argument. Choose $\psi = 0$. Again, consider the curve $\gamma(x^{1})$ and the component $U(\partial_{x^{2}},\partial_{x^{3}})$. As above, none of the other terms apart from $\bar A$ contribute to $U(\partial_{x^{2}},\partial_{x^{3}})$. Thus, along the $x^1$-axis, the component
$U(\partial_{x^2},\partial_{x^3})$ is determined entirely by the $A$-term. Since
\begin{equation*}
    \bar A=\Hess_{\Sph}v-\frac12(\Delta_{\Sph}v)h
\end{equation*}
and $h(\partial_{x^2},\partial_{x^3})=0$ along this axis, this component is
given by $\Hess_{\Sph}v(\partial_{x^2},\partial_{x^3})$
evaluated at $p$ and $-p$. Hence the parity of this component is
controlled by the corresponding values of the mixed Hessian of $v$, which can be chosen without fixed parity. For example,
\begin{equation*}
    v = (1 + x^{1})x^{2}x^{3} \big|_{\Sph}.
\end{equation*}
At the points $\pm p = \pm(1,0,0),$ the coordinate vector fields $\partial_{x^{2}}$ and $\partial_{x^{3}}$ are tangent to $\Sph$. We compute
\begin{equation*}
\Hess_{\Sph}v(\partial_{x^2},\partial_{x^3})\big|_p = 2,
\qquad
\Hess_{\Sph}v(\partial_{x^2},\partial_{x^3})\big|_{-p} = 0.
\end{equation*}
Therefore,
\begin{equation*}
U_{\gamma(x^1)}(\partial_{x^2},\partial_{x^3}) = |x^1|^{-3}
\begin{cases}
2, & x^1>0,\\
0, & x^1<0.
\end{cases}
\end{equation*}
The above is neither even nor odd, and hence has no fixed parity.

To conclude the proof, we consider coordinate changes as in Definition \ref{DefAsymptoticChanges}. We start with assuming $Q=\mathrm{Id}.$ The induced tensor components of $U$ in the coordinates $y$ are given by
\begin{align*}
    U^y_{ij}(f(x))=\frac{\partial x^l}{\partial y^i}\frac{\partial x^k}{\partial y^j}U^x_{lk}(x)=\left(J^TU^x(x)J\right)_{ij}
\end{align*}
for all $i,j=1,2,3,$ and where we denote  we denote $U^x_{lk}=U_x(\partial_{x^l},\partial_{x^k})$ and adopt the corresponding convention for $U^y_{ij}$. Also, the Jacobian of the coordinate change from $x$ to $y$ by $J:=\left(\frac{\partial x^i}{\partial y^j}\right)_{ij}.$ It follows directly that $J$ is the identity in highest order, i.e., $J_{ij}=\delta_{ij}+O_2\left(|x|^{-\sigma}\right)$ and so
\begin{align}\label{eq: U in y-coords}
    U^y_{ij}(f(x))=U^x_{ij}(x)+O_2\left(|x|^{-\alpha-\sigma}\right).
\end{align}

Let us now notice that if $|x|>>R$, then the whole line segment $\sigma:[0,1]\to \mathbb{R}^3$ connecting $x$ to $f(x)=x+O(|x|^{1-\sigma})$ lies in $\mathbb{R}^3\backslash\overline{B_R(0)}$. This follows as $\sigma(t)=(1-t)x+tf(x)=tO(|x|^{1-\sigma}) + x$ and
\begin{align*}
|x + tO(|x|^{1-\sigma})|\geq \big\vert \:|x| - |tO(|x|^{1-\sigma})|\: \big\vert=|x| |1 - |tO(|x|^{-\sigma})| \:|=|x|(1+tO(|x|^{-\sigma})) \: \text{for any } t\in [0,1].
\end{align*}
Thus, there exists some $\tilde{R}>R$ such that if $|x|>\tilde{R}$, then $|x + tO(|x|^{1-\sigma})|>R$ for all $t\in [0,1]$. Then, restricting to the asymptotic region $\mathbb{R}^3\backslash\overline{B_{\tilde{R}}(0)}$ and using that $U^y_{ij}$ are smooth, by the mean value theorem we have
\begin{align}\label{RT-MeanValue}
    U^y_{ij}(f(x))=U^y_{ij}(x+h(x))=U^y_{ij}(x)+\nabla_y U^y_{ij}(x+th(x))\cdot h(x)
\end{align}
for some $t\in[0,1],$ where $h(x)=O\left(|x|^{1-\sigma}\right)$ by \eqref{eq: decay preserving coord change}. Hence, by \eqref{eq: U in y-coords} we have $|\nabla_y U^y_{ij}(x+th(x))\cdot h(x)|=O\left(|x|^{-\alpha-\sigma}\right).$ Thus, from \eqref{eq: U in y-coords}-\eqref{RT-MeanValue}, we find:
\begin{align*}
U^y_{ij}(x)=U^{x}_{ij}(x) + O(|x|^{-\alpha-\sigma}).
\end{align*}
Therefore
\begin{align*}
U^y_{ij}(x)\pm U^y_{ij}(-x)=U^x_{ij}(x)\pm U^x_{ij}(-x) + O(|x|^{-\alpha-\sigma}),
\end{align*}
which shows that the non-vanishing of $U^x_{ij}(x)\pm U^x_{ij}(-x)$ at order $|x|^{-\alpha}$ is invariant under the coordinate change.

Consider now the case of a rotation such that $y=Qx.$ Then, the components of the matrices $U^x(x)$ and $U^y(f(x))$ relate via
\begin{align*}
    U^y(f(x))=U^y(Qx)=Q^TU^x(x)Q.
\end{align*}
Since $Q(-x)=-Qx,$ it follows that rotations preserve the (lack of-)parity properties of $U:$ Assume $U^x_{ij}(x)\neq \pm U^x_{ij}(-x)$ for some $i,j\in\lbrace1,2,3\rbrace$ at some point $x.$ Since $Q,Q^{T}$ are invertible, this implies that these matrices also satisfy $Q^TU^x(-x)Q\neq \pm Q^TU^x(x)Q$, thus and $$U^y(-f(x))=Q^TU^x(-x)Q\neq \pm Q^TU^x(x)Q=\pm U^y(f(x)).$$
Hence there are some $k,l\in \lbrace1,2,3\rbrace$ such that $U^y_{kl}(f(x))\neq \pm U^y_{kl}(-f(x)).$

Finally, since a general admissible transformation is a linear combination of the previous two cases, we see that the (non)-parity of $U$ is preserved in leading order under coordinate changes of the form \eqref{eq: decay preserving coord change}.
\end{proof}


Applying the conformal method to the tuple $\left(\mathbb{R}^3,g_{\mathbb{E}^3}, K=U, \mu=0, j=0\right)$, we can use this result to construct more general initial data sets with corresponding TT-tensor satisfying the ECE and preserving the arbitrary nature of $U$ asymptotically in leading order.

\begin{theorem}\label{cor: ids with prescribed leading K}
Let $(M^3,\bar g)$ be an $C^{\infty}_{-\sigma}$-AE manifold with respect to a structure of infinity $\Phi_x$ with coordinates $\{x^i\}_{i=1}^3,$ with $\sigma>\frac{1}{2}.$ Let us assume that $Y([g])>0$, and let $\alpha>\frac{3}{2}$ be such that $\alpha \in(\mathbb{R}\setminus\mathcal{E})\cup\lbrace 2,3\rbrace,$ and $U_0$ be a smooth symmetric $(0,2)$-tensor on the asymptotic end which is TT with respect to the Euclidean metric such that 
\begin{align*}
U_0 = O_{\infty}(|x|^{-\alpha}) \text{ as } |x|\to \infty.
\end{align*} 
Then, there exists a maximal vacuum initial data set $(M,\tilde g,\tilde K)$ such that
$\tilde g$ is conformal to $\bar g$ and
\begin{enumerate}
\item If $\alpha\in (\frac{3}{2},2)$, then $\tilde K - U_0 = o_{\infty}(|x|^{-\alpha})$ as $|x|\to \infty$;
\item If $\alpha\geq 2$, then $\tilde K - U_0 = O_{\infty}(|x|^{-2})$ as $|x|\to \infty$.
\end{enumerate}
In particular, for $\alpha=2$ there exist such $U_0$ so that $\tilde{K}=O_{\infty}(|x|^{-2})$ and has no particular asymptotic parity behaviour.
\end{theorem}
\begin{proof}

Let $U_0=O\left(|x|^{-\alpha}\right),$ $\alpha>\frac{3}{2}$ be an arbitrary Euclidean TT-tensor on $\mathbb{R}^3\backslash\overline{B_R(0)}.$ We know the set of such tensor fields is non-empty by Lemma \ref{thm: arbitrary delta-U^TT}. Then, extend such $U_0$ to $M^3$ with a cut-off function so that the resulting tensor exactly agrees with $U_0$ outside of a compact set. We will keep the same notation $U_0$ for the associated tensor field on $M^3$. In general, $U_{0}$ is not $\bar{g}$-trace-free nor $\bar{g}$-divergence free. In order to construct a $\bar{g}$-TT tensor out of it, we define:
\begin{equation*}
    \hat{U} := U_{0} - \frac{1}{3}\trace_{\bar{g}}U_{0}\bar{g},
\end{equation*}
making $\hat{U}$ $\bar{g}-$trace-free. Now, we attempt to find a solution $X$ to 
\begin{equation}\label{TT-restoration}
    \Delta_{\bar{g},\mathrm{conf}}X = \Div_{\bar{g}}\hat{U}.
\end{equation}
Since $U_{0} \in W^{k,p}_{-\alpha}$ for any $p>1$ and $k\in\mathbb{N}$, by the decay assumed on $g$, $\hat{U} \in W^{1,p}_{-\alpha}$, and $\Div_{\bar{g}}\hat{U} \in L^{p}_{-\alpha-\sigma-1}(M^3)$ due to $\mathrm{div}_{\bar{g}}\hat{U}$ vanishing to leading order by construction. Since $\alpha+\sigma+1>3$, then \cite[Theorem 4.6]{MaxwellRoughAE} grants the existence of a solution $X\in W^{k,2}_{-\rho}(M^3)$ to (\ref{TT-restoration}) for any $\rho\in (0,1)$ and $k\in \mathbb{N}$ arbitrary. Thus,
\begin{equation}\label{ConfMethodTTtensor}
    \bar{U} := \hat{U} - \pounds_{\bar{g},\mathrm{conf}}X
\end{equation}
is $\bar{g}-$TT. It then follows that, asymptotically,
\begin{align*}
\bar{U}-U_0&=-\frac{1}{3}\trace_{\bar{g}}U_{0}\bar{g}-\pounds_{\bar{g},\mathrm{conf}}X=O_{\infty}(|x|^{-\alpha-\sigma})+O_{\infty}(|x|^{-\rho-1})=O_{\infty}(|x|^{-\rho-1}).
\end{align*}

Now in order to apply the conformal method to $(\bar{g}, \bar{K}:=\bar{U})$ and find a conformal factor $\varphi$ tending to $1$ at infinity such that the transformed initial data set satisfies the Einstein constraint equations, we require $\varphi$ to solve the maximal Lichnerowicz equation
\begin{align}\label{ConfMethodLichnerowiczEq}
-8\Delta_{\bar{g}}\varphi=-R_{\bar{g}}\varphi+ |\bar{U}|^2_{\bar{g}}\varphi^{-7}.
\end{align}
As $\bar{g}$ is Yamabe-positive, \cite[Theorem 6.3]{MaxwellRoughAE} implies the existence of a unique positive solution $\varphi$ such that $\varphi\to 1$ at infinity. Moreover, since $R_{\bar{g}}\in W^{k-2,p}_{-\sigma-2}(M^3)$ and $\bar{U}=O_{\infty}(|x|^{-\rho-1})$, $\varphi-1\in W^{k,p}_{-\sigma'}(M^3)$, for $\sigma'=\sigma$ if $\sigma<1$ and $\sigma'<1$ arbitrary if $\sigma\geq 1$. Then, the initial data set
$$\left(\tilde{g}:=\varphi^4\bar{g}, \tilde{K}:=\varphi^{-2}\bar{U}\right)$$
is a maximal solution to the vacuum ECE, implying in particular that $\tilde{K}$ is $\tilde{g}$-TT.

Finally, concerning the asymptotics of $\tilde{K}$, one has that
\begin{align*}
\varphi^{-2}\bar{U}-U_0&=\bar{U}-U_0 + O(|x|^{-\sigma'})O(|\bar{U}|)=O_{\infty}(|x|^{-\rho-1}) + O(|x|^{-\sigma'})O(|U_0|),\\
&=O_{\infty}(|x|^{-\rho-1}) + o(|x|^{-\alpha}).
\end{align*}
Thus, if $\alpha\in (\frac{3}{2},2)$, there exists some $\rho\in (0,1)$ such that $\rho+1>\alpha$ and thus $\tilde{K}-U_0=o(|x|^{-\alpha})$ as required. On the other hand, if $\alpha\geq 2$, then as $\varphi=1+O\left(|x|^{-\sigma}\right)$ and $\mathrm{tr}_{\bar{g}}U_0=o\left(|x|^{-\alpha}\right),$ we have
\begin{align}
\tilde{K}&=\varphi^{-2}\left(U_0-\pounds_{g,\mathrm{conf}}X -\left(\frac{1}{3}\mathrm{tr}_{\bar{g}}U_0\right)\bar{g}\right)=U_0 + \pounds_{g,\mathrm{conf}}X + o(|x|^{-\alpha}) \text{ as } |x|\to\infty,
\end{align}
where $\pounds_{g,\mathrm{conf}}X$ satisfies \eqref{eq: expansion L_g,conf X upto O(r^-2)} and thus its leading order of (exactly at order $|x|^{-2}$) is odd. Then if $\alpha=2$, by prescribing $U_0$ with non-trivial even part (for instance via Lemma \ref{thm: arbitrary delta-U^TT}), we have $\tilde{K}=O(|x|^{-2})$ (and no better) without any specific parity.
\end{proof}

Before proving Theorem A, let us just notice that any AE Yamabe positive manifold carries AS metrics:
\begin{proposition}\label{Prop-ExistenceOfSchwarzMetrics}
Let $(M^3,g)$ be a smooth Yamabe-positive AE manifold. Then, $M^3$ carries (infinitely many) smooth asymptotically Schwarzschildian Yamabe positive metrics.
\end{proposition}
\begin{proof}
Under our hypothesis, by \cite[Lemma 5.2]{MaxwellDiltsYamabeAE}, $(M^3,g)$ admits a 1-point conformal compactification $(\hat{M},\hat{g})$ with $\hat{g}\in W^{2,p}(\hat{M})$, $p>\frac{3}{2}$, and $Y([\hat{g}])>0$. We may then approach $\hat{g}$ by smooth metrics in $W^{2,p}(\hat{M})$ and we claim that for $\tilde{g}\in C^{\infty}(\hat{M})$ sufficiently close to $g$ in $W^{2,p}$, the associated Yamabe invariant $Y([\tilde{g}])>0$. To see this, consider $\{\tilde{g}_j\}\subset C^{\infty}(\hat{M})$ to be one such approximating sequence and let $\varphi\in W^{1,2}(\hat{M})$. Then, rewrite:
\begin{align}\label{YamabeContinuity.1}
\int_{\hat{M}}|\nabla\varphi|^2_{\hat{g}_j}d\mu_{\hat{g}_j}=\int_{\hat{M}}|\nabla\varphi|^2_{\hat{g}}f_jd\mu_{\hat{g}}+\int_{\hat{M}}(\hat{g}-\hat{g}_j)(\nabla\varphi,\nabla\varphi) f_jd\mu_{\hat{g}},
\end{align}
where $f_j=\frac{\sqrt{\mathrm{det}(\tilde{g}_j)}}{\sqrt{\mathrm{det}(\tilde{g})}}$. We notice then that:
\begin{align*}
\big\vert\int_{\hat{M}}|\nabla\varphi|^2_{\hat{g}}f_jd\mu_{\hat{g}}-\int_{\hat{M}}|\nabla\varphi|^2_{\hat{g}}d\mu_{\hat{g}}\big\vert\leq \int_{\hat{M}}|\nabla\varphi|^2_{\hat{g}}|f_j-1|d\mu_{\hat{g}}\leq \Vert f_j-1 \Vert_{C^{0}v}\int_{\hat{M}}|\nabla\varphi|^2_{\hat{g}}d\mu_{\hat{g}}.
\end{align*}
Since $f_j\xrightarrow[j\to\infty]{C^0\left(\hat{M}\right)} 1$, given $\epsilon>0$, for sufficiently large $j$ it holds that 
\begin{align*}
\int_{\hat{M}}|\nabla\varphi|^2_{\hat{g}}f_jd\mu_{\hat{g}}\geq (1-\epsilon)\int_{\hat{M}}|\nabla\varphi|^2_{\hat{g}}d\mu_{\hat{g}}.
\end{align*}
A similar analysis for the second term in \eqref{YamabeContinuity.1} allows us to estimate it as
\begin{align*}
\big\vert\int_{\hat{M}}(\hat{g}-\hat{g}_j)(\nabla\varphi,\nabla\varphi) f_jd\mu_{\hat{g}}\big\vert\leq C\Vert \hat{g}-\hat{g}_j\Vert_{C^0(\hat{M})}(1+\Vert 1-f_j\Vert_{C^0(\hat{M})})\int_{\hat{M}}\vert \nabla\varphi\vert^2_{\hat{g}}d\mu_{\hat{g}},
\end{align*}
for a fixed constant $C>0$. Thus, given $\epsilon>0$, it follows that
\begin{align*}
\big\vert\int_{\hat{M}}(\hat{g}-\hat{g}_j)(\nabla\varphi,\nabla\varphi) f_jd\mu_{\hat{g}}\big\vert\leq \epsilon\int_{\hat{M}}\vert \nabla\varphi\vert^2_{\hat{g}}d\mu_{\hat{g}}
\end{align*}
for all $j$ sufficiently large. Therefore, given $\epsilon>0$, we see from \eqref{YamabeContinuity.1} that
\begin{align}\label{YamabeContinuity.2}
\int_{\hat{M}}|\nabla\varphi|^2_{\hat{g}_j}d\mu_{\hat{g}_j}\geq (1-2\epsilon)\int_{\hat{M}}|\nabla\varphi|^2_{\hat{g}}d\mu_{\hat{g}}
\end{align}
holds for all $j$ sufficiently large. 

Let us now consider
\begin{align*}
\big\vert\int_{\hat{M}}R_{\hat{g}}\varphi^2d\mu_{\hat{g}} - \int_{\hat{M}}R_{\hat{g}_j}\varphi^2d\mu_{\hat{g}_j} \big\vert&\leq \int_{\hat{M}}|R_{\hat{g}}-R_{\hat{g}_j}|\varphi^2d\mu_{\hat{g}} + \int_{\hat{M}}|R_{\hat{g}_j}\varphi^2(1-f_j)|d\mu_{\hat{g}} 
\end{align*}
Using the critical embedding $W^{1,2}(\hat{M})\hookrightarrow L^{2^{*}}(\hat{M})=L^{6}(\hat{M})$, we see that $\varphi^2\in L^3(\hat{M})$ and since the conjugate Lebesgue exponent is $3'=\frac{3}{2}$, we have
\begin{align*}
\int_{\hat{M}}|R_{\hat{g}}-R_{\hat{g}_j}|\varphi^2d\mu_{\hat{g}}\leq \Vert R_{\hat{g}}-R_{\hat{g}_j}\Vert_{L^{\frac{3}{2}}(\hat{M})}\Vert \varphi^2\Vert_{L^{3}(\hat{M})} \leq \Vert R_{\hat{g}}-R_{\hat{g}_j}\Vert_{L^{\frac{3}{2}}(\hat{M},d\mu_{\hat{g}})}\Vert \varphi\Vert^2_{L^{6}(\hat{M},d\mu_{\hat{g}})}.
\end{align*}
Since by hypothesis $R_{\hat{g}_j}\xrightarrow[]{L^{p}(\hat{M})} R_{\hat{g}}$ for some $p>\frac{3}{2}$, we see that
\begin{align*}
\int_{\hat{M}}|R_{\hat{g}}-R_{\hat{g}_j}|\varphi^2d\mu_{\hat{g}}\leq \epsilon\Vert \varphi\Vert^2_{L^{2^{*}}(\hat{M},d\mu_{\hat{g}})}
\end{align*}
for all $j$ large enough, and a similar analysis gives us
\begin{align*}
\int_{\hat{M}}|R_{\hat{g}_j}\varphi^2(1-f_j)|d\mu_{\hat{g}}\leq \Vert 1-f_j\Vert_{C^{0}(\hat{M})}\left( \Vert R_{\hat{g}}-R_{\hat{g}_j}\Vert_{L^{\frac{3}{2}}(\hat{M})} + \Vert R_{\hat{g}}\Vert_{L^{\frac{3}{2}}(\hat{M})}\right)\Vert \varphi\Vert^2_{L^{6}(\hat{M},d\mu_{\hat{g}})},
\end{align*}
which again implies
\begin{align*}
\int_{\hat{M}}|R_{\hat{g}_j}\varphi^2(1-f_j)|d\mu_{\hat{g}}\leq \epsilon \Vert \varphi\Vert^2_{L^{2^{*}}(\hat{M},d\mu_{\hat{g}})}
\end{align*}
Putting all the above together, we find that, for any given $\epsilon>0$,
\begin{align}\label{YamabeContinuity.3}
\int_{\hat{M}}R_{\hat{g}_j}\varphi^2d\mu_{\hat{g}_j}\geq \int_{\hat{M}}R_{\hat{g}}\varphi^2d\mu_{\hat{g}} - \epsilon \Vert \varphi\Vert^2_{L^{2^{*}}(\hat{M},d\mu_{\hat{g}})},
\end{align}
as long as $j$ is large enough. Thus, putting together \eqref{YamabeContinuity.2}-\eqref{YamabeContinuity.3}, we find:
\begin{align}\label{YamabeContinuity.4}
\int_{\hat{M}}(|\nabla \varphi|^2_{\hat{g}_j} + R_{\hat{g}_j}\varphi^2)d\mu_{\hat{g}_j} \geq (1-\epsilon) \int_{\hat{M}}(|\nabla \varphi|^2_{\hat{g}} + R_{\hat{g}}\varphi^2)d\mu_{\hat{g}} - \epsilon \Vert \varphi\Vert^2_{L^{2^{*}}(\hat{M},d\mu_{\hat{g}})}
\end{align}
as long as $j$ is large enough. That is, given $\epsilon>0$, the above procedure fixes some $N_0(\epsilon)\in \mathbb{N}$ such that for all $j>N_0$ the estimate \eqref{YamabeContinuity.4} holds. Having these parameters fixed for a small $\epsilon$, let $j>N_0$ and be arbitrary but fixed and notice that as long as $\Vert 1-f_j\Vert_{C^0(\hat{M})}\leq \epsilon$, then
\begin{align*}
\Vert \varphi\Vert_{L^{2^{*}}(\hat{M},d\mu_{\hat{g}_j})}\leq (1+\epsilon)^{\frac{1}{6}} \Vert \varphi\Vert_{L^{2^{*}}(\hat{M},d\mu_{\hat{g}})},
\end{align*} 
which implies
\begin{align*}
\frac{\int_{\hat{M}}(|\nabla \varphi|^2_{\hat{g}_j} + R_{\hat{g}_j}\varphi^2)d\mu_{\hat{g}_j}}{\Vert \varphi\Vert^2_{L^{2^{*}}(\hat{M},d\mu_{\hat{g}_j})}} \geq \frac{1-\epsilon}{(1+\epsilon)^{\frac{1}{3}}}\frac{\int_{\hat{M}}(|\nabla \varphi|^2_{\hat{g}} + R_{\hat{g}}\varphi^2)d\mu_{\hat{g}}}{\Vert \varphi\Vert^2_{L^{2^{*}}(\hat{M},d\mu_{\hat{g}})}} - \frac{\epsilon}{(1+\epsilon)^{\frac{1}{3}}} 
\end{align*}
for any $\varphi\in W^{1,2}(\hat{M})$, such that $\varphi\not\equiv 0$. This directly implies
\begin{align*}
Y([\hat{g}_j])\geq \frac{1-\epsilon}{(1+\epsilon)^{\frac{1}{3}}} Y([\hat{g}]) - \frac{\epsilon}{(1+\epsilon)^{\frac{1}{3}}},
\end{align*}
which for a choice of $\epsilon$ small enough grants $Y([\hat{g}_j])>0$.

Having shown the that $\hat{M}$ carries a smooth Yamabe positive metric $\tilde{g}$, the analysis of Lee-Parker in \cite[Theorem 6.5]{LeeParker} shows that $(M^3=\hat{M}\backslash \{p_{\infty}\},\gamma =G^4_{L_{\bar{g}}}\bar{g})$ is AS in inverted normal coordinates, where $\bar{g}$ is a suitable element in the conformal class of $[\tilde{g}]$ and $G_{L_{\bar{g}}}$ stands for the Green function of the conformal Laplacian $L_{\bar{g}}= -8\Delta_{\bar{g}}+R_{\bar{g}}$.
\end{proof}
\bigskip

Using the above proposition, we may rephrase Theorem \ref{cor: ids with prescribed leading K} in the context of Schwarzschildian metrics. This result then shows that the absence of parity for $\tilde{K}$ cannot be fixed by simply demanding more decay on $\tilde{g}$ and leads us to the proof of Theorem \ref{ThmA}:

\medskip

\noindent\emph{Proof of Theorem \ref{ThmA}.} By Proposition \ref{Prop-ExistenceOfSchwarzMetrics} we may equip $M^3$ with such a smooth Yamabe positive AS metric $\bar{g}$. Then, Theorem \ref{cor: ids with prescribed leading K} grants the existence of a maximal vacuum initial data set $(M,\tilde g,\tilde K)$ such that $\tilde g$ is conformal to $\bar g$ and were $\tilde K$ obeys the stated asymptotics. Writing $\tilde g=\varphi^4\bar{g}$, we see that $\varphi$ satisfies (\ref{ConfMethodLichnerowiczEq}) and thus $\Delta_{\bar{g}}\varphi=O_{\infty}(|x|^{-3-\epsilon})$ for some $\epsilon>0$, which proves that $\varphi$ admits an asymptotic harmonic expansion of the form $\varphi=1+\frac{C}{|x|}+O_{\infty}(|x|^{-1-\epsilon'})$ and establishes the AS claim for $\tilde{g}$. The lack of parity for $\tilde{K}$ with respect to $\Phi_x$ or any other admissible coordinate system compatible with follows by Theorem \ref{cor: ids with prescribed leading K} and Lemma \ref{Lemma-ParityInvariance}. Finally, the resulting initial data set satisfies both conditions of Corollary \ref{cor: convergence ADM-AM full K}, which then establishes the convergence of the ADM angular momentum.
\qed


\bigskip
\begin{remark}
    One can see that the conserved quantities of linear and angular momentum are continuous with respect to high order perturbations. In order to do this, one applies an implicit function theorem type of argument as in \cite[Theorem 12.2]{choquet2009general}.
\end{remark}

We have thereby studied the different parts of the second fundamental form, establishing a rich class of physical initial data sets with well-defined angular momentum but without satisfying any RT type parity conditions.
These initial data sets are vacuum, maximal and exhibit certain asymptotic spherical symmetry by allowing for coordinates in which the metric is asymptotically Euclidean.

\bibliographystyle{amsplain}
\bibliography{bib}

@article{BartnikMass,
  ids       = {bartnik1986mass},
  author    = {Bartnik, Robert},
  title     = {The mass of an asymptotically flat manifold},
  journal   = {Comm. Pure Appl. Math.},
  volume    = {39},
  number    = {5},
  pages     = {661--693},
  year      = {1986},
  doi       = {10.1002/cpa.3160390505}
}

@article{Bartnik1,
  author    = {Bartnik, Robert},
  title     = {Phase space for the {Einstein} equations},
  journal   = {Comm. Anal. Geom.},
  volume    = {13},
  number    = {5},
  pages     = {845--885},
  year      = {2005},
  doi       = {10.4310/CAG.2005.v13.n5.a1}
}

@article{beig1996momentum,
  author    = {Beig, Robert and {\'O} Murchadha, Niall},
  title     = {The momentum constraints of general relativity and spatial conformal isometries},
  journal   = {Comm. Math. Phys.},
  volume    = {176},
  number    = {3},
  pages     = {723--738},
  year      = {1996},
  doi       = {10.1007/BF02099258}
}

@article{bowen-york1980,
  author    = {Bowen, Jeffrey M. and York, Jr., James W.},
  title     = {Time-asymmetric initial data for black holes and black-hole collisions},
  journal   = {Phys. Rev. D},
  volume    = {21},
  number    = {8},
  pages     = {2047--2055},
  year      = {1980},
  doi       = {10.1103/PhysRevD.21.2047}
}

@article{CB-C,
  ids       = {choquet1981elliptic},
  author    = {Choquet-Bruhat, Yvonne and Christodoulou, Demetrios},
  title     = {Elliptic systems in {$H_{s,\delta}$} spaces on manifolds which are {Euclidean} at infinity},
  journal   = {Acta Math.},
  volume    = {146},
  pages     = {129--150},
  year      = {1981},
  doi       = {10.1007/BF02392460}
}

@article{chrusciel1987angular,
  author    = {Chru{\'s}ciel, Piotr T.},
  title     = {On angular momentum at spatial infinity},
  journal   = {Classical Quantum Gravity},
  volume    = {4},
  number    = {6},
  pages     = {L205},
  year      = {1987},
  doi       = {10.1088/0264-9381/4/6/002}
}

@article{CorvinoCOM,
  author    = {Corvino, Justin and Wu, Haotian},
  title     = {On the center of mass of isolated systems},
  journal   = {Classical Quantum Gravity},
  volume    = {25},
  number    = {8},
  pages     = {085008},
  year      = {2008},
  doi       = {10.1088/0264-9381/25/8/085008}
}

@article{Dain2001TwoKerr,
  author    = {Dain, Sergio},
  title     = {Initial data for two {Kerr}-like black holes},
  journal   = {Phys. Rev. Lett.},
  volume    = {87},
  number    = {12},
  pages     = {121102},
  year      = {2001},
  doi       = {10.1103/PhysRevLett.87.121102}
}

@article{Dain2006Variational,
  author    = {Dain, Sergio},
  title     = {A variational principle for stationary, axisymmetric solutions of {Einstein}'s equations},
  journal   = {Classical Quantum Gravity},
  volume    = {23},
  number    = {23},
  pages     = {6857},
  year      = {2006},
  doi       = {10.1088/0264-9381/23/23/016}
}

@article{Dain2008JDG,
  author    = {Dain, Sergio},
  title     = {Proof of the angular momentum-mass inequality for axisymmetric black holes},
  journal   = {J. Differential Geom.},
  volume    = {79},
  number    = {1},
  pages     = {33--67},
  year      = {2008},
  doi       = {10.4310/jdg/1207834657}
}

@article{MaxwellDiltsYamabeAE,
  author    = {Dilts, James and Maxwell, David},
  title     = {{Yamabe} classification and prescribed scalar curvature in the asymptotically {Euclidean} setting},
  journal   = {Comm. Anal. Geom.},
  volume    = {26},
  number    = {5},
  pages     = {1127--1168},
  year      = {2018},
  doi       = {10.4310/CAG.2018.v26.n5.a5}
}

@article{MaxwellHorizon,
  author    = {Maxwell, David},
  title     = {Solutions of the {Einstein} constraint equations with apparent horizon boundaries},
  journal   = {Comm. Math. Phys.},
  volume    = {253},
  number    = {3},
  pages     = {561--583},
  year      = {2005},
  doi       = {10.1007/s00220-004-1237-x}
}

@article{EichmairWillmore,
  author    = {Eichmair, Michael and Koerber, Thomas},
  title     = {The {Willmore} center of mass of initial data sets},
  journal   = {Comm. Math. Phys.},
  volume    = {392},
  number    = {2},
  pages     = {483--516},
  year      = {2022},
  doi       = {10.1007/s00220-022-04349-2}
}

@article{EichmaierMetzger,
  author    = {Eichmair, Michael and Metzger, Jan},
  title     = {Unique isoperimetric foliations of asymptotically flat manifolds in all dimensions},
  journal   = {Invent. Math.},
  volume    = {194},
  number    = {3},
  pages     = {591--630},
  year      = {2013},
  doi       = {10.1007/s00222-013-0452-5}
}

@article{CB-WellPosedness1,
  author    = {Four{\`e}s-Bruhat, Yvonne},
  title     = {Th{\'e}or{\`e}me d'existence pour certains syst{\`e}mes d'{\'e}quations aux d{\'e}riv{\'e}es partielles non lin{\'e}aires},
  journal   = {Acta Math.},
  volume    = {88},
  pages     = {141--225},
  year      = {1952},
  doi       = {10.1007/BF02392131}
}

@article{HY,
  author    = {Huisken, Gerhard and Yau, Shing-Tung},
  title     = {Definition of center of mass for isolated physical systems and unique foliations by stable spheres with constant mean curvature},
  journal   = {Invent. Math.},
  volume    = {124},
  number    = {1-3},
  pages     = {281--311},
  year      = {1996},
  doi       = {10.1007/s002220050054}
}

@article{IsenbergCMC,
  author    = {Isenberg, James},
  title     = {Constant mean curvature solutions of the {Einstein} constraint equations on closed manifolds},
  journal   = {Classical Quantum Gravity},
  volume    = {12},
  number    = {9},
  pages     = {2249--2274},
  year      = {1995},
  doi       = {10.1088/0264-9381/12/9/013}
}

@article{LeeParker,
  author    = {Lee, John M. and Parker, Thomas H.},
  title     = {The {Yamabe} problem},
  journal   = {Bull. Amer. Math. Soc. (N.S.)},
  volume    = {17},
  number    = {1},
  pages     = {37--91},
  year      = {1987},
  doi       = {10.1090/S0273-0979-1987-15514-5}
}

@article{Lockhart,
  author    = {Lockhart, Robert B.},
  title     = {Fredholm properties of a class of elliptic operators on non-compact manifolds},
  journal   = {Duke Math. J.},
  volume    = {48},
  number    = {1},
  pages     = {289--312},
  year      = {1981}
}

@article{MaxwellRoughClosed,
  author    = {Maxwell, David},
  title     = {Rough solutions of the {Einstein} constraint equations on compact manifolds},
  journal   = {J. Hyperbolic Differ. Equ.},
  volume    = {2},
  pages     = {521--546},
  year      = {2005},
  doi       = {10.1142/S021989160500049X}
}

@article{MaxwellRoughAE,
  ids       = {maxwell2004rough},
  author    = {Maxwell, David},
  title     = {Rough solutions of the {Einstein} constraint equations},
  journal   = {J. Reine Angew. Math.},
  volume    = {590},
  pages     = {1--29},
  year      = {2006}
}

@article{McOwen,
  author    = {McOwen, Robert C.},
  title     = {The behavior of the {Laplacian} on weighted {Sobolev} spaces},
  journal   = {Comm. Pure Appl. Math.},
  volume    = {32},
  number    = {6},
  pages     = {783--795},
  year      = {1979},
  doi       = {10.1002/cpa.3160320604}
}

@article{NirenbergWalker,
  author    = {Nirenberg, Louis and Walker, Homer F.},
  title     = {The null spaces of elliptic partial differential operators in {$\mathbb{R}^n$}},
  journal   = {J. Math. Anal. Appl.},
  volume    = {42},
  number    = {2},
  pages     = {271--301},
  year      = {1973},
  doi       = {10.1016/0022-247X(73)90138-8}
}

@incollection{beig1998generalized,
  author    = {Beig, Robert},
  title     = {Generalized {Bowen--York} initial data},
  booktitle = {Mathematical and Quantum Aspects of Relativity and Cosmology},
  editor    = {Cotsakis, Spiros and Gibbons, Gary W.},
  series    = {Lecture Notes in Physics},
  volume    = {537},
  pages     = {55--69},
  publisher = {Springer},
  address   = {Berlin},
  year      = {2000},
  doi       = {10.1007/3-540-46671-1_3}
}

@incollection{cederbaum2023coordinates,
  author    = {Cederbaum, Carla and Graf, Melanie},
  title     = {Coordinates are messy---not only in general relativity},
  booktitle = {Gravity, Cosmology, and Astrophysics: A Journey of Exploration and Discovery with Female Pioneers},
  editor    = {Hartmann, Betti and Kunz, Jutta},
  pages     = {273--288},
  publisher = {Springer},
  address   = {Cham},
  year      = {2023},
  doi       = {10.1007/978-3-031-42096-2_11}
}

@incollection{CB-WellPosedness2,
  author    = {Choquet-Bruhat, Yvonne},
  title     = {The {Cauchy} problem},
  booktitle = {Gravitation: An Introduction to Current Research},
  editor    = {Witten, Louis},
  publisher = {Wiley},
  address   = {New York},
  year      = {1962}
}

@incollection{york1979kinematics,
  author    = {York, Jr., James W.},
  title     = {Kinematics and dynamics of general relativity},
  booktitle = {Sources of Gravitational Radiation},
  editor    = {Smarr, Larry L.},
  pages     = {83--126},
  publisher = {Cambridge University Press},
  address   = {Cambridge},
  year      = {1979}
}

@book{choquet2009general,
  author    = {Choquet-Bruhat, Yvonne},
  title     = {General relativity and the {Einstein} equations},
  series    = {Oxford Mathematical Monographs},
  publisher = {Oxford University Press},
  address   = {Oxford},
  year      = {2009}
}

@book{RingstromBook,
  author    = {Ringstr{\"o}m, Hans},
  title     = {The {Cauchy} problem in general relativity},
  series    = {ESI Lectures in Mathematics and Physics},
  publisher = {European Mathematical Society (EMS)},
  address   = {Z{\"u}rich},
  year      = {2009}
}

@article{AvalosCompactification,
  title={Sobolev regularity of compactified 3-manifolds and the ADM Center of Mass},
  author={Avalos, Rodrigo},
  journal={Annals of PDE},
  volume={12},
  number={2},
  pages={35},
  year={2026},
  publisher={Springer}
}

@article{bieri2025asymptotically,
  title={Asymptotically Euclidean solutions of the constraint equations with prescribed asymptotics},
  author={Bieri, Lydia and Garfinkle, David and Isenberg, James and Maxwell, David and Wheeler, James},
  journal={Journal of Mathematical Physics},
  volume={67},
  number={10},
  year={2026},
  publisher={AIP Publishing}
}

@misc{cederbaum2026geometrically,
  author    = {Cederbaum, Carla and Metzger, Jan},
  title     = {Geometrically defined asymptotic coordinates in general relativity},
  note      = {arXiv:2604.07168},
  year      = {2026}
}
\end{document}